%% file: QuantumAlgo_FFG12.tex
\documentclass[12pt]{elsarticle}
\usepackage{graphicx}
\usepackage{placeins}
\usepackage{amssymb}    
\usepackage{epstopdf}
\usepackage{comment}
\usepackage{braket}
\usepackage{xcolor}
\usepackage{hyperref}
\usepackage[final]{pdfpages}
\usepackage{frcursive}
\usepackage{bbm}
\usepackage{mathtools}
\usepackage{tabularx}
\usepackage{algorithm}
\usepackage{algorithmic}
\usepackage[normalem]{ulem}
\usepackage{multirow}
\usepackage{upgreek}

\usepackage{yfonts}
\usepackage{lscape}
\usepackage{epsfig}
\usepackage{fullpage}
\usepackage[titletoc]{appendix}
\usepackage{fancyhdr}
\usepackage{tikz}
\usetikzlibrary{quantikz}
\usepackage{amsmath,amssymb,xspace}
\usepackage{tabularx}
\usepackage{mathrsfs}

\newcommand{\bx}{{\boldsymbol{x}}}
\newcommand{\bJ}{{\boldsymbol{J}}}
\newcommand{\by}{{\boldsymbol{y}}}

\newcommand{\bu}{{\boldsymbol{u}}}

\newcommand{\balpha}{{\boldsymbol{\alpha}}}

\newcommand{\bC}{{\boldsymbol{C}}}

\newcommand{\bv}{{\boldsymbol{v}}}

\newcommand{\br}{{\boldsymbol{r}}}
\newcommand{\bp}{{\boldsymbol{p}}}
\newcommand{\bq}{{\boldsymbol{q}}}

\newcommand{\bP}{\boldsymbol{P}}

\newcommand{\R}{\mathbb{R}}
\newcommand{\C}{\mathbb{C}}

\newcommand{\I}{\mathbb{I}}
\newcommand{\G}{\mathbb{O}}

\newcommand{\etal}{\textit{et al}\;}

\newcommand{\bl}{\begin{law}}
\newcommand{\el}{\end{law}}
\newcommand{\bthm}{\begin{thm}}
\newcommand{\ethm}{\end{thm}}

\newfont{\bbb}{msbm10 scaled\magstep1}
\newtheorem{theo}{Theorem}[section]

\newtheorem{lemma}{Lemma}[section]
\newtheorem{prop}{Proposition}[section]

\let \leq \leqslant
\let \geq \geqslant

{ \par \medskip \par
  \noindent \textit{\textbf{Demonstration\/}} : }{\null \hfill $\Box$ \par }

\makeatletter
\newcommand{\doublewidetilde}[1]{{%
  \mathpalette\double@widetilde{#1}%
}}
\newcommand{\double@widetilde}[2]{%
  \sbox\z@{$\m@th#1\widetilde{#2}$}%
  \ht\z@=.9\ht\z@
  \widetilde{\box\z@}%
}

\begin{document}

\begin{frontmatter}

\title{Generalized Relativistic Bregman-Nesterov Dynamics for Optimization and Quantum Implementation}
\author[carl]{Jason Lee Dever}
\ead{JasonDever@cmail.carleton.ca}

\author[ipl,inrs]{François Fillion-Gourdeau}
\ead{francois.fillion@inrs.ca}

\author[carl,crm]{Emmanuel Lorin}
\ead{elorin@math.carleton.ca}

\author[ipl,inrs]{Steve MacLean}
\ead{steve.maclean@inrs.ca}

\author[ucsb]{Xu Yang}
\ead{xuyang@math.ucsb.edu}

\address[carl]{School of Mathematics and Statistics, Carleton University, Ottawa, Canada, K1S 5B6}
\address[crm]{Centre de Recherches Math\'{e}matiques, Universit\'{e} de Montr\'{e}al, Montr\'{e}al, Canada, H3T~1J4}
\address[ucsb]{Department of Mathematics, University of California Santa Barbara, Santa Barbara,  USA, 93106,}
\address[ipl]{Infinite Potential Laboratories, Waterloo, Ontario, Canada, N2L 0A9}
\address[inrs]{INRS-\'Energie, Mat\'eriaux et T\'el\'ecommunications, Varennes, Qu\'ebec, Canada, J3X 1S2}

\begin{abstract}
We propose a relativistic quantum generalization of Euclidean Bregman dynamics for high-dimensional optimization. Starting from the Bregman Lagrangian, we replace the quadratic kinetic term with its relativistic counterpart, while keeping the same temporal scalings. We then propose an extension based on the $n$-dimensional time-dependent Dirac equation whose positive-energy semiclassical branch reproduces the relativistic Bregman flow, with Nesterov dynamics as a particular case. By analyzing the semiclassical and nonrelativistic limits of the negative-energy branch, we argue that relativistic quantum effects introduce Klein tunneling, an additional mechanism for exploring nonconvex objective landscapes, and enable the identification of both minima and maxima. The resulting quantum evolution is unitary, allowing for efficient quantum implementations based on the quantum lattice Boltzmann or Fourier spectral methods. We analyze the computational complexity of these approaches and present preliminary numerical experiments illustrating the proposed framework.
\end{abstract}

\begin{keyword} 
Nesterov optimization algorithm, quantum lattice Boltzmann, Dirac equation, quantum algorithm.
\end{keyword}

\end{frontmatter}

\section{Introduction}
High-dimensional optimization is a fundamental problem in scientific computing, machine learning, and applied mathematics, that becomes particularly challenging when the objective landscape is high-dimensional, non-convex and contains multiple local minima.
For $f$ smooth, it is usually defined as the following minimization problem in $\Omega \subseteq \R^n$:
\begin{eqnarray}\label{min}
\min_{\bx\in\Omega} f(\bx) \, .
\end{eqnarray}
Over the years, a broad range of methods have been developed to tackle such optimization problems, including gradient-based \cite{nocedal2006numerical} and derivative-free deterministic methods \cite{conn2009derivativefree}, convex optimization techniques \cite{boyd2004convex}, stochastic optimization algorithms \cite{bottou2018optimization}, metaheuristics such as simulated annealing \cite{kirkpatrick1983annealing} and particle-swarm optimization \cite{kennedy1995particle}, evolutionary approaches including genetic algorithms \cite{gen1999genetic} and differential evolution \cite{storn1997differential}, as well as more quantum-inspired optimization strategies \cite{gharehchopogh2023quantum}. A particularly successful class of optimization methods is based on Nesterov's accelerated gradient scheme \cite{nesterov}, which combines first-order information with an inertial mechanism to achieve faster convergence than standard gradient descent for smooth convex problems. In particular, Nesterov acceleration has an optimal convergence rate under standard smoothness assumptions, while remaining relatively simple to implement and computationally inexpensive per iteration.

Nesterov's algorithm can also be interpreted as a continuous-time accelerated dynamical system, referred to as \textit{Nesterov dynamics} \cite{candes}. The latter actually describes a classical damped particle evolving under a potential force related to the objective function as $-\nabla f(\bx)$. The Bregman Lagrangian framework of Wibisono \etal \cite{wibisono2016variational}, based on a variational principle, generalizes such dynamics to a broader class of accelerated optimization methods. In its Euclidean form, both the quadratic kinetic term and the objective potential in the Lagrangian are weighted by temporal scaling functions which provide a damping mechanism. A particular choice of these functions yields the continuous Nesterov equation. 

The Bregman variational formulation can also be used as a foundation for quantum optimization methods. For instance, in Quantum Hamiltonian Descent (QHD), the Bregman Hamiltonian is quantized to obtain a Schr\"odinger equation with temporally scaled kinetic and potential terms \cite{leng2023quantumhamiltoniandescent,leng-shi}. The resulting quantum evolution can explore the objective landscape through interference and tunneling. These features make this formulation relevant for nonconvex and global optimization.

Relativistic optimization provides another ``physically inspired'' modification of the classical dynamics. The dissipative relativistic formulation of Fran\c{c}a \etal \cite{QRN} replaces the Newtonian momentum-velocity relation by its relativistic version, which bounds the velocity and can regulate the solution in regions of large gradients, potentially improving the stability of the method. 


\subsection{Objectives}

The objectives of this work are twofold. First, we construct a relativistic quantum Bregman dynamics by deforming the Euclidean Bregman Lagrangian and proposing an extension of the resulting Hamiltonian based on the $n$-dimensional time-dependent Dirac equation. To remain consistent with the standard framework, we adopt the same temporal scalings. We derive the semiclassical and nonrelativistic limits to show some properties of this dynamics and its consistency with the standard Bregman formulation. Second, we develop a gate-based implementation of this evolution that can be implemented on a quantum computer, for use in a hybrid quantum-classical optimization procedure.

Direct quantization of the relativistic Bregman Hamiltonian yields a scalar square-root pseudo-differential operator that could be used directly. However, the Hamiltonian is nonlocal. Our choice of a Dirac equation is an additional modeling assumption, motivated by its local, first-order spatial structure and its two kinetic-energy branches. In particular, these branches permit mechanisms such as Klein tunneling that are absent from the square-root model. The Klein-Gordon equation is another possible and natural relativistic extension. However, its second-order time dependence makes the development of quantum algorithms more cumbersome \cite{PhysRevA.99.012323}. By contrast, the Dirac equation is intrinsically first order in time, local and is based on a Hermitian Hamiltonian, which can be implemented on a quantum computer by adapting known strategies. 

Our general optimization approach combines quantum exploration with classical local refinement. We evolve a quantum state under the Bregman-scaled Dirac Hamiltonian and use position measurements to construct candidate points that initialize a classical optimizer. Thus, the quantum stage is included to provide useful initial guesses, which are improved by a classical optimization method designed for convex problems.

To implement the quantum stage of the optimization procedure, we introduce two methods for evolving an $n$-dimensional Dirac spinor on a spatial grid. The first generalizes the three-dimensional algorithm of \cite{ffg} based on the quantum lattice Boltzmann (QLB) formulation \cite{succi,cpc2012}. The second uses the quantum Fourier transform (QFT) \cite{QFT} to implement a Fourier spectral method that accommodates general time-dependent scaling coefficients. We analyze the computational complexity of both methods within the gate-based quantum computing paradigm. Some preliminary numerical classical and quantum experiments are also proposed.

\subsection{Classical Bregman dynamics and the Nesterov specialization}\label{subsec:classical_bregman}
The Euclidean Bregman Lagrangian \cite{wibisono2016variational} yields the family of classical equations
\begin{equation}\label{eq:intro_bregman_dynamics}
m\ddot{\bx}+m(\dot\gamma_3-\dot\gamma_1)\dot{\bx}
+e^{2\gamma_1+\gamma_2}\nabla f(\bx)=\boldsymbol{0},
\end{equation}
where $m>0$ and $\{\gamma_i\}_{i=1,2,3}$ are smooth temporal scaling functions. Section~\ref{sec:rel_bregman} introduces the underlying Lagrangian and its relativistic deformation.

To recover the usual continuous Nesterov dynamics, we simply  select the polynomial Bregman scaling functions
\begin{eqnarray}\label{eq:nesterov_scaling}
\gamma_1(t)=\log 2-\log t,
\qquad
\gamma_2(t)=2\log t-\log 4,
\qquad
\gamma_3(t)=2\log t,
\qquad t>0.
\end{eqnarray}
With $m=1$ and this scaling, equation~\eqref{eq:intro_bregman_dynamics} becomes

\begin{equation}\label{classical}
\ddot{\bx}+\cfrac{3}{t}\dot{\bx}+\nabla f(\bx)=\boldsymbol{0},\qquad t>0.
\end{equation}
This is the continuous-time version \cite{candes} of Nesterov acceleration \cite{nesterov}. A corresponding discrete scheme, with step size $\nu_k$ and initial points $\bx_0,\by_0$, is
\begin{equation}\label{Nes1}
\begin{aligned}
\by_{k+1}&=\bx_k-\nu_k\nabla f(\bx_k),\\
\bx_{k+1}&=\by_{k+1}+\cfrac{k}{k+3}(\by_{k+1}-\by_k),
\end{aligned}
\end{equation}
which is the standard Nesterov algorithm.
Thus Nesterov dynamics is a particular member of the Euclidean Bregman family.

\subsection{Quantum Bregman dynamics}\label{subsec:QN}
The canonical quantization of the Euclidean Bregman Hamiltonian gives
\begin{equation}\label{eq:intro_quantum_bregman}
{\tt i}\hbar\partial_t\psi
=\left[-\cfrac{\hbar^2}{2m}e^{\gamma_1(t)-\gamma_3(t)}\Delta
+e^{\gamma_1(t)+\gamma_2(t)+\gamma_3(t)}f(\bx)\right]\psi,
\end{equation}
where $\psi$ is the wavefunction. 
This is the general scaled Schr\"odinger form considered by Leng \etal in Quantum Hamiltonian Descent \cite{leng2023quantumhamiltoniandescent}. The temporal coefficients encode the classical damping while preserving unitary quantum evolution. An alternative approach introduces Kostin damping via a potential term that depends on the wave function \cite{QN,kostin}. While this approach is justified in the nonrelativistic case, it cannot be easily generalized to the relativistic regime. It relies on the phase of the Schrödinger wavefunction to generate friction in the associated hydrodynamic velocity field; for a multicomponent Dirac spinor, no unique Lorentz-covariant scalar phase plays the same role, making a consistent relativistic generalization nontrivial.
Furthermore, the resulting Dirac equation becomes non-linear, considerably complicating a quantum-computing implementation.

\subsection{Organization}
Section~\ref{sec:rel_bregman} introduces the relativistic deformation of the Euclidean Bregman Lagrangian, derives its classical dynamics and Hamiltonian formulation, and identifies the Nesterov specialization. Section~\ref{sec:RQND} is devoted to the construction of the associated Dirac dynamics, its formal semiclassical correspondence with the classical Bregman flow, and the nonrelativistic limits of both energy branches. Section~\ref{sec:num_meth} presents the quantum lattice Boltzmann and Fourier numerical methods for the scaled Dirac equation. Their quantum implementations and computational costs are given in Section~\ref{sec:Dirac}. Section~\ref{sec:num} presents numerical experiments while Section~\ref{sec:conclusion} concludes the paper.

\section{A relativistic deformation of the Bregman Lagrangian}\label{sec:rel_bregman}

The starting point of our approach is the Euclidean Bregman framework, where we replace the quadratic kinetic term by a relativistic one. This deformation is adopted as an ansatz. Its nonrelativistic limit recovers Euclidean Bregman dynamics, thereby providing a consistency check of the proposed construction. 

\subsection{Relativistic Bregman ansatz}

Following the variational formulation of accelerated optimization introduced by Wibisono \etal \cite{wibisono2016variational}, we consider the following Euclidean Bregman Lagrangian
\begin{eqnarray}\label{eq:euclidean_bregman}
\mathcal{L}_{\rm B}(\bx,\bv,t)
=e^{\gamma_3(t)+\gamma_1(t)}\ell_{\mathrm{B}}(e^{-\gamma_1(t)}\bv)
-e^{\gamma_1(t)+\gamma_2(t)+\gamma_3(t)}f(\bx),
\end{eqnarray}
where $\ell_{\mathrm{B}}(\bv)=m|\bv|^2/2$ is the kinetic term, $m>0$, and $\bv=\dot{\bx}$. Here, $\gamma_i$ are differentiable scalar functions of time. The corresponding Euler-Lagrange equation yields \eqref{eq:intro_bregman_dynamics}. 

By keeping the same temporal scalings, the relativistic deformation is introduced as
\begin{eqnarray}\label{eq:rel_bregman_lagrangian}
\mathcal{L}_c(\bx,\bv,t)
=e^{\gamma_3(t)+\gamma_1(t)}\ell_c(e^{-\gamma_1(t)}\bv)
-e^{\gamma_1(t)+\gamma_2(t)+\gamma_3(t)}f(\bx),
\end{eqnarray}
where, for $c>0$,
\begin{eqnarray}\label{eq:rel_particle_lagrangian}
\ell_c(\bv)
=mc^2\Big(1-\sqrt{1-\cfrac{|\bv|^2}{c^2}}\Big),
\qquad |\bv|<c.
\end{eqnarray}
The function $\ell_c$ differs from the conventional free-particle Lagrangian $-mc^2\sqrt{1-|\bv|^2/c^2}$ by the additive constant $mc^2$. In \eqref{eq:rel_bregman_lagrangian}, this produces a term that depends only on time and therefore does not affect the Euler-Lagrange equation for $\bx$. This convention is convenient as $\ell_c(\boldsymbol{0})=0$ and allows to recover the nonrelativistic limit directly, without an extra constant term.

Equation \eqref{eq:rel_bregman_lagrangian} is adopted as a relativistic Bregman ansatz, with the exact same time-dependent scalings. The parameter $c$ bounds the scaled velocity $e^{-\gamma_1(t)}\bv$, so that the admissible optimization velocities satisfy $|\bv|<ce^{\gamma_1(t)}$. The following subsections derive its Euler--Lagrange dynamics, time-dependent velocity bound, nonrelativistic limit, and Hamiltonian formulation.

\subsection{Euler-Lagrange dynamics}

The canonical momentum is obtained by differentiating the full Lagrangian \eqref{eq:rel_bregman_lagrangian} with respect to $\bv$:
\begin{eqnarray*}
\bP:=\cfrac{\partial\mathcal{L}_c}{\partial\bv}
= e^{\gamma_3(t)} \cfrac{m \bu }{\sqrt{1 - \cfrac{\bu^{2}}{c^{2}}}} := e^{\gamma_3(t)} \bp_{c} \, ,
\end{eqnarray*}
where $\bu=e^{-\gamma_1(t)}\dot{\bx}$.
Thus, $\bp_c$ is distinct from the canonical momentum $\bP$ of the full Lagrangian. The Euler-Lagrange equation for \eqref{eq:rel_bregman_lagrangian} reads
\begin{eqnarray*}
\dot{\bP}-\cfrac{\partial\mathcal{L}_c}{\partial\bx}
=\cfrac{d}{dt}\left(e^{\gamma_3(t)}\bp_c\right)
+e^{\gamma_1(t)+\gamma_2(t)+\gamma_3(t)}\nabla f(\bx)=\boldsymbol{0} \, .
\end{eqnarray*}
Dividing by $e^{\gamma_3(t)}$, we obtain the relativistic system of equations given by
\begin{eqnarray}\label{eq:rel_bregman_flow}
\dot{\bp}_c &=& - \dot\gamma_3(t)\bp_c
-e^{\gamma_1(t)+\gamma_2(t)}\nabla f(\bx),\\
\label{eq:rel_bregman_flow_x}
\dot{\bx}&=&
 e^{\gamma_1(t)}\cfrac{c \bp_c}{\sqrt{m^2 c^2+|\bp_c|^2}}.
\end{eqnarray}
The first term on the right-hand side of \eqref{eq:rel_bregman_flow}, $-\dot\gamma_3(t)\bp_c$, represents linear damping of the rescaled momentum whenever $\dot\gamma_3(t)\geq0$. In the absence of the objective force, the momentum evolves as $\bp_c(t)=e^{-(\gamma_3(t)-\gamma_3(t_0))}\bp_c(t_0)$, thus showing enhanced decay as $\gamma_3$ increases. Also, we have $|\dot{\bx}|<ce^{\gamma_1(t)}$ for every finite momentum in this dynamics. The relativistic deformation imposes a time-dependent speed bound on the optimization trajectory, even in regions where $|\nabla f|$ is large. Therefore, the velocity along a given trajectory can slow down in two different ways: one is the momentum damping (connected to $\gamma_{3}$) while the other comes from the explicit time-dependence of the scaling (connected to $\gamma_{1}$). 

Our formulation extends the dissipative relativistic dynamics of Fran\c{c}a \etal \cite{QRN} by introducing Bregman temporal scalings, including a scaling of the velocity inside the kinetic term. Their dynamics is recovered from \eqref{eq:rel_bregman_flow} as a special case, for which $\gamma_1=\gamma_2=0$ and $\gamma_3(t)=\lambda t$, where $\lambda>0$ is a constant damping coefficient. 

\subsection{Nonrelativistic and Nesterov limits}

For $|\bv|/c\ll1$, the relativistic kinetic Lagrangian satisfies
\begin{eqnarray}\label{eq:rel_lagrangian_expansion}
\ell_c(\bv)=\cfrac{m}{2}|\bv|^2\Big[1+\cfrac{|\bv|^2}{4c^2}+\mathcal{O}\!\Big(\cfrac{|\bv|^4}{c^4}\Big)\Big].
\end{eqnarray}
Substituting $\bv \rightarrow e^{-\gamma_1(t)}\bv$ and keeping the leading quadratic kinetic term recovers the Euclidean Bregman Lagrangian \eqref{eq:euclidean_bregman}, and hence its Euler-Lagrange equation \eqref{eq:intro_bregman_dynamics}. With the Nesterov scaling \eqref{eq:nesterov_scaling} and $m=1$, the limiting equation is precisely \eqref{classical}. Therefore, our ansatz reduces to the well-known Bregman and Nesterov dynamics in the nonrelativistic limit where $e^{-\gamma_1(t)}|\dot{\bx}|/c\ll1$. 

At finite $c$, the same Nesterov scaling gives $\dot\gamma_3(t)=2/t$, $e^{\gamma_1(t)}=2/t$, and $e^{\gamma_1(t)+\gamma_2(t)}=t/2$. The relativistic system \eqref{eq:rel_bregman_flow}-\eqref{eq:rel_bregman_flow_x} therefore becomes
\begin{eqnarray}\label{eq:rel_nesterov_momentum}
\dot{\bp}_c = -\cfrac{2}{t}\bp_c-\cfrac{t}{2}\nabla f(\bx),
\qquad
\dot{\bx}=\cfrac{2}{t}\cfrac{\bp_c}{\sqrt{m^2+|\bp_c|^2/c^2}}.
\end{eqnarray}
Since the scaling is singular at $t=0$, we initialize at $t_0>0$, with $\bx(t_0)=\bx_0$ and finite rescaled momentum $\bp_c(t_0)=\bp_0$. The velocity relation imposes the speed bound $|\dot{\bx}|<2c/t$ for $t>0$.

\subsection{Hamiltonian formulation}

The Legendre transform of the full Lagrangian \eqref{eq:rel_bregman_lagrangian} gives
\begin{eqnarray}\label{eq:rel_bregman_hamiltonian}
\mathcal{H}_c(\bx,\bP,t) &=&e^{\gamma_3(t)+\gamma_1(t)}
\sqrt{m^2c^4+c^2e^{-2\gamma_{3}(t)}|\bP|^2}-mc^2 e^{\gamma_3(t)+\gamma_1(t)} \nonumber \\
& &+ e^{\gamma_1(t)+\gamma_2(t)+\gamma_3(t)}f(\bx).
\end{eqnarray}
Hamilton's equations recover \eqref{eq:rel_bregman_flow}--\eqref{eq:rel_bregman_flow_x} upon setting $\bp_c=e^{-\gamma_3(t)}\bP$. The Hamiltonian \eqref{eq:rel_bregman_hamiltonian} provides the starting point for the quantum construction in Section~\ref{sec:RQND}.

\section{Relativistic quantum Bregman dynamics}\label{sec:RQND}
We now propose a Dirac-type spinorial extension of the relativistic Bregman Hamiltonian framework of Section~\ref{sec:rel_bregman}, discuss its relevance to optimization, and examine its semiclassical and nonrelativistic limits. For this purpose, we start by presenting the $n$-dimensional Dirac equation, which will be the foundation for our algorithm.

\subsection{The $n$-dimensional Dirac equation}

To introduce the Dirac equation in arbitrary dimension, we borrow some elements of the construction laid out in \cite{cossetti2020absence}. Let $n$ denote the space dimension. The Dirac Hermitian matrices $\alpha_i,\beta\in\C^{N\times N}$, with $i,j=1,\dots,n$, satisfy
\begin{eqnarray*}
	\{\alpha_i,\alpha_j\} &=& 2\delta_{ij}\I_N,\\
	\{\alpha_i,\beta\} &=& \G_N,\\
	\beta^2 &=& \I_N,
\end{eqnarray*}
where $\I_N$ and $\G_N$ are the identity and null matrices in $\C^{N\times N}$, respectively, while $\delta_{ij}$ is the Kronecker delta function.

We seek a ``standard-like'' representation of the Dirac matrices in which
\begin{eqnarray}
	\label{eq:dirac_mat}
	\alpha_i
	=
	\begin{pmatrix}
		\G_{N_2} & \Sigma_i\\
		\Sigma_i & \G_{N_2}
	\end{pmatrix}
	=
	\sigma_x\otimes\Sigma_i,
	\qquad
	\beta
	=
	\begin{pmatrix}
		\I_{N_2} & \G_{N_2}\\
		\G_{N_2} & -\I_{N_2}
	\end{pmatrix} =  \sigma_z\otimes\I_{N_2},
\end{eqnarray}
where $N_2=N/2$. The matrices $\Sigma_i\in\C^{N_2\times N_2}$ are chosen Hermitian and satisfy
\begin{eqnarray*}
	\{\Sigma_i,\Sigma_j\}
	=
	2\delta_{ij}\I_{N_2}.
\end{eqnarray*}
The matrices $\Sigma_j$ can be decomposed as a tensor-product construction in terms of the Pauli matrices $\sigma_x,\sigma_y,\sigma_z$, as described below.

\medskip

\noindent\underline{Odd spatial dimension: $n=2\ell_S-1$}. We set
\begin{eqnarray*}
	N=2^{\ell_S},
	\qquad
	N_2=2^{\ell_S-1},
\end{eqnarray*}
and, for $l=1,\dots,\ell_S-1$, define
\begin{eqnarray}
	\label{Sigm_odd}
	\left.
	\begin{array}{rcl}
		\Sigma_{2l-1}
		&=&
		\sigma_z^{\otimes(l-1)}
		\otimes\sigma_x
		\otimes\I_2^{\otimes(\ell_S-l-1)},
		\\[1mm]
		\Sigma_{2l}
		&=&
		\sigma_z^{\otimes(l-1)}
		\otimes\sigma_y
		\otimes\I_2^{\otimes(\ell_S-l-1)},
		\\[1mm]
		\Sigma_{2\ell_S-1}
		&=&
		\sigma_z^{\otimes(\ell_S-1)}.
	\end{array}
	\right.
\end{eqnarray}
In this case, the representation has the minimal spinor dimension
\begin{eqnarray*}
	N=2^{\lfloor(n+1)/2\rfloor}.
\end{eqnarray*}

\medskip

\noindent\underline{Even spatial dimension: $n=2\ell_S$}. In this case, we adopt a non-minimal representation of dimension
\begin{eqnarray*}
	N=2^{\ell_S+1},
	\qquad
	N_2=2^{\ell_S},
\end{eqnarray*}
and, for $l=1,\dots,\ell_S$, define
\begin{eqnarray}
	\label{Sigm_even}
	\left.
	\begin{array}{rcl}
		\Sigma_{2l-1}
		&=&
		\sigma_z^{\otimes(l-1)}
		\otimes\sigma_x
		\otimes\I_2^{\otimes(\ell_S-l)},
		\\[1mm]
		\Sigma_{2l}
		&=&
		\sigma_z^{\otimes(l-1)}
		\otimes\sigma_y
		\otimes\I_2^{\otimes(\ell_S-l)}.
	\end{array}
	\right.
\end{eqnarray}
The dimension of these matrices is twice that of the irreducible representation for even $n$. It is adopted here because it leads to the same matrix structure for both even and odd $n$, with Hermitian $\Sigma_i$ matrices and $\beta$ in block-diagonal form. 

Since the matrices $\alpha_j$ are Hermitian and satisfy $\alpha_j^2=\I_N$, their spectrum is
\begin{eqnarray*}
	\sigma(\alpha_j)=\{+1,-1\},
\end{eqnarray*}
with multiplicity $N_2$ for each eigenvalue.

The free {\it $n$-dimensional time-dependent Dirac equation}, without damping and external fields, reads
\begin{eqnarray}
	\label{eq:dirac_td}
	{\tt i}\hbar\partial_t\Psi(\bx,t)
	=
	H_{\mathrm{free}}\Psi(\bx,t),
	\qquad
	H_{\mathrm{free}}
	:=
	-{\tt i}\hbar c\,\boldsymbol{\alpha}\cdot\nabla
	+
	\beta mc^2.
\end{eqnarray}
The spinor wave function belongs to
\begin{eqnarray*}
	\Psi
	\in
	C^1\!\left([0,T];L^2(\mathbb{R}^n,\mathbb{C}^N)\right)
	\cap
	C^0\!\left([0,T];H^1(\mathbb{R}^n,\mathbb{C}^N)\right),
\end{eqnarray*}
where, for the representation adopted here,
\begin{eqnarray*}
	N=2^{1+\lfloor n/2\rfloor},
\end{eqnarray*}
and
\begin{eqnarray*}
	L^2(\R^n,\C^N)
	=
	\Big\{
	\Psi:\R^n\to\C^N
	\ \Big|
	\|\Psi\|_{L^2}^2
	:=
	\int_{\R^n}|\Psi(\bx)|^2\,d\bx
	<\infty
	\Big\}.
\end{eqnarray*}

\subsection{Relativistic effects relevant for optimization}\label{subsec:RelOpt}
We first qualitatively discuss the unscaled ($\gamma_{1}(t) = \gamma_{2}(t) = \gamma_{3}(t) = 0$) Dirac equation to motivate the investigation of quantum relativistic effects in optimization and develop some intuition on its dynamics. Its two kinetic-energy branches permit new mechanisms for exploring nonconvex landscapes that are not present in the nonrelativistic regime, such as Klein tunneling, and suggest that negative-energy dynamics can be leveraged to search for maxima. The Bregman temporal scalings are introduced in the next subsection.

On $\mathbb{R}^n\times[0,T]$, this model reads as
\begin{eqnarray}
	\label{eq:dirac_td_f}
		{\tt i}\hbar \partial_t \Psi(\bx,t)  = \big(H_{\mathrm{free}} + f(\bx)\I_{N} \big) \Psi(\bx,t)  \, , 
\end{eqnarray}
where the objective function $f$ enters as a scalar potential multiplying the spinor identity.

\begin{figure}[htbp]
	\centering
	\includegraphics[width=0.8\textwidth]{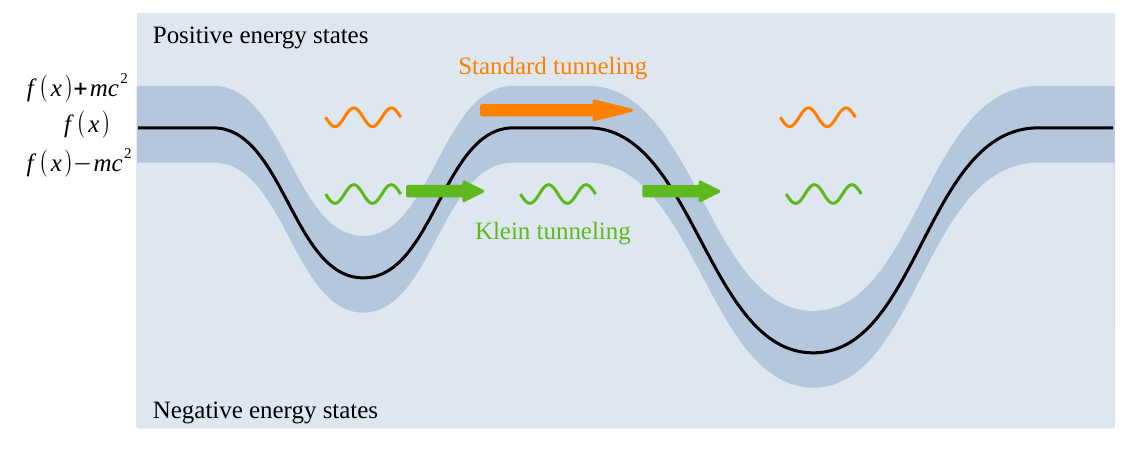}
	\caption{Two possible tunneling mechanisms allowing for the exploration of the potential landscape: standard tunneling and Klein tunneling. The dark area corresponds to the classically forbidden region, where the solutions are evanescent, while the pale shade corresponds to either positive or negative energy states, where solutions are propagating. The arrows correspond to a tunneling process in the classically forbidden region. }
	\label{fig:klein}
\end{figure}

For fixed $m$ and a time-independent objective potential, the local dispersion relation is given by
\begin{equation*}
E=f(\bx)\pm\sqrt{c^2|\bp|^2+m^2c^4},
\end{equation*}
where $E$ is the energy of the wave and $\bp$ is its momentum. This relation allows us to classify the qualitative behavior and properties of the solution \cite{Greiner2000}.  
The regions $E-f>mc^2$ and $E-f<-mc^2$ in the local spectrum can sustain propagative modes on the positive and negative kinetic-energy branches, respectively (see Fig. \ref{fig:klein}). The intermediate region $|E-f|<mc^2$ is classically forbidden and thus, exhibits evanescent and tunneling behavior, with turning thresholds at $|E-f|=mc^2$.

Figure~\ref{fig:klein} illustrates two possible channels for exploring the landscape. In ordinary tunneling, a wavepacket near a local minimum can penetrate a finite forbidden region and reach another propagating region. This mechanism also occurs in Schr\"odinger dynamics; its effectiveness depends on the incident state and the barrier profile.

Klein tunneling additionally involves transitions between opposite kinetic-energy branches \cite{Klein1929,Greiner2000,Katsnelson2006}. For positive-branch propagation near $\bx_0$ and negative-branch propagation at $\bx_K$, this mechanism can occur when the energy of a given mode satisfies
\begin{equation*}
f(\bx_0)+mc^2<E<f(\bx_K)-mc^2.
\end{equation*}
Such an energy interval exists when $f(\bx_K)-f(\bx_0)>2mc^2$. This condition gives a necessary criterion for the existence of Klein tunneling, but the actual transmission efficiency depends also on the potential shape, the incident momentum, the initial state and the mass gap. In this sense, decreasing $m$ lowers this threshold and may facilitate access to the Klein regime, but does not automatically improve escape from a local well.

Quantum relativistic effects based on the negative-energy branch also suggests another optimization mechanism beyond global exploration via Klein tunneling: generating candidates for maxima of $f$. As shown in Sections~\ref{subsec:semiclassical_bregman} and~\ref{subsec:NR}, the semiclassical dynamics of the Dirac equation predicts an ascending Bregman flow for the negative-energy branch, while its nonrelativistic limit is transformed by complex conjugation into the positive-branch Schr\"odinger form for $-f$. This motivates heuristically that negative-energy dynamics can be used for maximization.

\subsection{Dirac-type extension of relativistic Bregman dynamics}

We first apply canonical quantization to the time-dependent Hamiltonian \eqref{eq:rel_bregman_hamiltonian}. Replacing the canonical momentum $\bP$ by $\widehat{\bP}=-{\tt i}\hbar\nabla$ yields
\begin{equation}\label{eq:quantized_rel_bregman_hamiltonian}
H_{\mathrm B}^{+}(t)
=e^{\gamma_1(t)+\gamma_3(t)}
\left[\sqrt{m^2c^4-\hbar^2c^2e^{-2\gamma_3(t)}\Delta}-mc^2\right]
+e^{\gamma_1(t)+\gamma_2(t)+\gamma_3(t)}f(\bx).
\end{equation}
This square-root pseudo-differential operator (see \cite{hor1,hor2,nir,gerard} for details) defines a scalar quantum evolution via ${\tt i}\hbar\partial_t\psi=H_{\mathrm B}^{+}(t)\psi$, which is first order in time  but becomes nonlocal in space. Instead of using this directly, we introduce a local, spinorial extension based on a Dirac Hamiltonian. This is an additional modeling choice, rather than a direct consequence of canonical quantization. The Clifford relations ensure agreement of the positive kinetic-energy dispersion with the square-root expression (up to the scalar rest-energy shift). However, their full quantum evolutions are not equivalent as both the objective potential and time-dependent coefficients can induce transitions between kinetic-energy branches, a phenomenon absent in \eqref{eq:quantized_rel_bregman_hamiltonian}.   

Using the Dirac matrices introduced in \eqref{eq:dirac_mat}, we define the proposed local first-order quantum relativistic dynamics by
\begin{equation}\label{damped_dirac}
\begin{aligned}
{\tt i}\hbar\partial_t\Psi(\bx,t)&=H_{\mathrm B}(t)\Psi(\bx,t),\\
H_{\mathrm B}(t)
&=-{\tt i}\hbar ce^{\gamma_1(t)}\boldsymbol{\alpha}\cdot \nabla 
+mc^2e^{\gamma_1(t)+\gamma_3(t)}\beta
+e^{\gamma_1(t)+\gamma_2(t)+\gamma_3(t)}f(\bx)\I_N.
\end{aligned}
\end{equation}
Here, $\Psi$ is an $N$-component spinor, $\boldsymbol{\alpha}=(\alpha_1,\ldots,\alpha_n)$ and $\beta$ are the Dirac matrices, and $f$ is the objective function. In \eqref{damped_dirac}, the scalar rest-energy term $-mc^2e^{\gamma_1(t)+\gamma_3(t)}\I_N$ has been absorbed into a time-dependent global phase, which leaves observables unchanged. The temporal coefficients encode the classical momentum damping, so that no additional nonunitary damping term is required to recover the corresponding classical dissipative dynamics. We refer to \eqref{damped_dirac} as \textit{relativistic quantum Bregman dynamics}, reserving \textit{relativistic quantum Nesterov dynamics} for the specialization with the scaling \eqref{eq:nesterov_scaling}.

\subsection{Semiclassical limit and classical dynamics}\label{subsec:semiclassical_bregman}
We now show formally that the positive-energy semiclassical limit of \eqref{damped_dirac} recovers the classical dynamics \eqref{eq:rel_bregman_flow}. We work on a time interval starting at $t_0>0$, with smooth coefficients and a smooth WKB solution before caustics. For fixed $c$, we consider the limit  $\hbar\to0$ and write the semiclassical ansatz as
\begin{equation*}
\Psi(\bx,t)=e^{{\tt i}S(\bx,t)/\hbar}
\left(a_0(\bx,t)+\mathcal{O}(\hbar)\right),
\end{equation*}
where $S$ is a real phase and $a_0$ is the leading complex spinor amplitude. Substituting this ansatz into \eqref{damped_dirac} gives, at leading order,
\begin{equation*}
\big[ce^{\gamma_1(t)}\boldsymbol{\alpha}\cdot\nabla S+mc^2e^{\gamma_1(t)+\gamma_3(t)}\beta+e^{\gamma_1(t)+\gamma_2(t)+\gamma_3(t)}f(\bx)\I_N\big]a_0=-\partial_tS\,a_0.
\end{equation*}
The Clifford relations give two energy branches of the Dirac symbol:
\begin{equation}\label{eq:semiclassical_energy_branches}
h_\pm(\bx,\bP,t)
=\pm e^{\gamma_1(t)+\gamma_3(t)}
\sqrt{m^2c^4+c^2e^{-2\gamma_3(t)}|\bP|^2}
+e^{\gamma_1(t)+\gamma_2(t)+\gamma_3(t)}f(\bx).
\end{equation}
The signs label the positive- and negative-energy eigenspaces of the kinetic Dirac symbol.
Let $h_{\mathrm D}(\bx,\bP,t)$ denote the matrix-valued Dirac symbol, obtained from $H_{\mathrm B}(t)$ by replacing $-{\tt i}\hbar\nabla$ with $\bP$. Wherever $a_0\neq0$, the leading-order amplitude equation requires $\partial_tS\,\I_N+h_{\mathrm D}(\bx,\nabla S,t)$ to be singular. Since each branch has multiplicity $N/2$, the solvability condition is
\begin{equation*}
\begin{aligned}
0&=\det\!\left[\partial_tS\,\I_N+h_{\mathrm D}(\bx,\nabla S,t)\right]\\
&=\left[(\partial_tS+h_+(\bx,\nabla S,t))
(\partial_tS+h_-(\bx,\nabla S,t))\right]^{N/2}.
\end{aligned}
\end{equation*}
Choosing $a_0$ in the eigenspace associated with $h_\pm$ selects the corresponding factor and yields the Hamilton-Jacobi equation
\begin{equation*}
\partial_tS+h_\pm(\bx,\nabla S,t)=0.
\end{equation*}
For the positive-energy branch, this equation reads
\begin{equation}\label{eq:bregman_hamilton_jacobi}
\partial_tS
+e^{\gamma_1(t)+\gamma_3(t)}
\sqrt{m^2c^4+c^2e^{-2\gamma_3(t)}|\nabla S|^2}
+e^{\gamma_1(t)+\gamma_2(t)+\gamma_3(t)}f(\bx)=0.
\end{equation}
Writing $\bP(t)=\nabla S(\bx(t),t)$ along a characteristic, the Hamilton-Jacobi equation gives Hamilton's equations
\begin{equation*}
\dot{\bx}=\nabla_{\bP}h_\pm(\bx,\bP,t),
\qquad
\dot{\bP}=-\nabla_{\bx}h_\pm(\bx,\bP,t).
\end{equation*}
Differentiating $h_+$ explicitly gives
\begin{equation}\label{eq:semiclassical_canonical_flow}
\begin{aligned}
\dot{\bx}
&=e^{\gamma_1(t)}\cfrac{e^{-\gamma_3(t)}\bP}
{\sqrt{m^2+e^{-2\gamma_3(t)}|\bP|^2/c^2}},\\
\dot{\bP}&=-e^{\gamma_1(t)+\gamma_2(t)+\gamma_3(t)}\nabla f(\bx).
\end{aligned}
\end{equation}
Introducing the rescaled momentum $\bp_c=e^{-\gamma_3(t)}\bP$ and differentiating gives
\begin{equation*}
\dot{\bp}_c
=-\dot\gamma_3(t)\bp_c+e^{-\gamma_3(t)}\dot{\bP}
=-\dot\gamma_3(t)\bp_c-e^{\gamma_1(t)+\gamma_2(t)}\nabla f(\bx).
\end{equation*}
Together with the velocity equation above, this recovers \eqref{eq:rel_bregman_flow} and \eqref{eq:rel_bregman_flow_x}. This establishes the positive-branch semiclassical consistency of the proposed Dirac extension with the classical relativistic Bregman flow.

For the negative-energy branch $h_-$ in \eqref{eq:semiclassical_energy_branches}, Hamilton's equations reverse the sign of the velocity relation while leaving the canonical force unchanged. With $\bq = - \bp_c=-e^{-\gamma_3(t)}\bP$, they become
\begin{equation}\label{eq:semiclassical_ascent_flow}
\begin{aligned}
\dot{\bx}&=e^{\gamma_1(t)}\cfrac{\bq}{\sqrt{m^2+|\bq|^2/c^2}},\\
\dot{\bq}&=-\dot\gamma_3(t)\bq
+e^{\gamma_1(t)+\gamma_2(t)}\nabla f(\bx).
\end{aligned}
\end{equation}
These equations coincide with the classical dynamics of Section~\ref{sec:rel_bregman} with $f$ replaced by $-f$. Therefore, the negative-energy branch generates an ascending flow, similar to the positive-energy Bregman flow but driving the dynamics toward maxima of the original objective function $f$. This demonstrates the relevance of the negative-energy sector to generate candidate maxima, while the positive-energy branch provides candidates for minima, allowing both types of extrema to be explored within the same relativistic quantum framework.

\subsection{Nonrelativistic limit of the scaled Dirac equation}\label{subsec:NR}
In this section, we derive the nonrelativistic limit of the Dirac equation \eqref{damped_dirac}. For this purpose, we adapt the symmetric branch decomposition of \cite{mauser} to the time-dependent scalings introduced in previous sections. The result holds on a fixed interval $[t_0,T]$, with $t_0>0$, under the sufficient regularity assumptions stated below.

Following \cite{mauser}, we first identify the two kinetic-energy branches. We define the following operator symbols (see \cite{hor1,hor2,nir,gerard} for details)
\begin{equation}\label{eq:scaled_kinetic_projectors}
\begin{aligned}
D_c(t,\bP)&=ce^{\gamma_1(t)}\boldsymbol{\alpha}\cdot\bP
+mc^2e^{\gamma_1(t)+\gamma_3(t)}\beta,\\
E_c(t,\bP)&=e^{\gamma_1(t)+\gamma_3(t)}
\sqrt{m^2c^4+c^2e^{-2\gamma_3(t)}|\bP|^2},\\
\Lambda_\pm(t,\bP)&=\cfrac12\left(\I_N\pm\cfrac{D_c(t,\bP)}{E_c(t,\bP)}\right),
\end{aligned}
\end{equation}
where $\Lambda_\pm(t,\widehat{\bP})$, with $\widehat{\bP}=-{\tt i}\hbar\nabla$, project onto the positive and negative branches of the kinetic Dirac operator.

We consider the nonrelativistic limit $c\to\infty$, keeping $m$, $\hbar$, and the scaling functions fixed on $[t_0,T]$. We write $\Psi^c$ for the corresponding solution of \eqref{damped_dirac}. 

To treat the two energy branches symmetrically, as in Section~3 of \cite{mauser}, we set
\begin{equation}\label{eq:scaled_branch_phases}
\begin{aligned}
\theta_c(t)&=\cfrac{1}{\hbar}\int_{t_0}^{t}mc^2e^{\gamma_{1}(s)+\gamma_{3}(s)}\,ds,\\
\phi_\pm^c(t)&=e^{\pm{\tt i}\theta_c(t)}
\Lambda_\pm(t,\widehat{\bP})\Psi^c(t).
\end{aligned}
\end{equation}
Then, the full wave function becomes $\Psi^c=e^{-{\tt i}\theta_c}\phi_+^c+e^{{\tt i}\theta_c}\phi_-^c$. To simplify the notation, we write $V(t,\bx)=e^{\gamma_1(t)+\gamma_2(t)+\gamma_3(t)}f(\bx)\I_N$, and omit the arguments of $\Lambda_\pm(t,\widehat{\bP})$ and $E_c(t,\widehat{\bP})$. Differentiating \eqref{eq:scaled_branch_phases} and using $\Lambda_\pm D_c=\pm E_c\Lambda_\pm$ gives the exact equations
\begin{equation}\label{eq:scaled_energy_branch_evolution}
\begin{aligned}
{\tt i}\hbar\partial_t\phi_\pm^c
&=\left[\pm\left(E_c-mc^2e^{\gamma_1(t)+\gamma_3(t)}\right)+V\right]\phi_\pm^c\\
&\quad+\left([\Lambda_\pm,V]+{\tt i}\hbar\partial_t\Lambda_\pm\right)
\left(\phi_\pm^c+e^{\pm2{\tt i}\theta_c}\phi_\mp^c\right) \, ,
\end{aligned}
\end{equation}
where  $[\Lambda_\pm,V]=\Lambda_\pm V-V\Lambda_\pm$. The last line takes into account the effects of the spatially varying potential and of the time-dependent projectors; the latter depend on time through $\gamma_3(t)$. The following proposition controls these remainder terms and yields decoupled nonrelativistic equations.

\begin{prop}[Nonrelativistic limit of the two energy branches]\label{prop:scaled_branch_limit}
Assume that $\gamma_{i}\in C^1([t_0,T];\R)$ with $i=1,2,3$, $f\in W^{4,\infty}(\R^n;\R)$, and that the initial data $\Psi_I^c=\Psi^c(t_0)$ are uniformly bounded in $H^4(\R^n)^N$. The parameters $m>0$, $\hbar>0$, and all coefficients are fixed as $c\to\infty$. Assume additionally that the projected initial data converge in $L^2(\R^n)^N$ when $c \to +\infty$, and denote their limits by $\phi_{\pm,I}^0$, that is:
\begin{equation*}
\Lambda_\pm(t_0,\widehat{\bP})\Psi_I^c
\xrightarrow[c\to\infty]{}\phi_{\pm,I}^0
\quad\text{in }L^2(\R^n)^N.
\end{equation*}
Then the amplitudes defined in \eqref{eq:scaled_branch_phases} satisfy
\begin{equation*}
\phi_\pm^c\xrightarrow[c\to\infty]{}\phi_\pm^0
\quad\text{in }C^0([t_0,T];L^2(\R^n)^N),
\end{equation*}
where $\phi_+^0$ and $\phi_-^0$ solve the two Schr\"odinger equations
\begin{align}
{\tt i}\hbar\partial_t\phi_+^0
&=\left[-\cfrac{\hbar^2}{2m}e^{\gamma_1(t)-\gamma_3(t)}\Delta
+e^{\gamma_1(t)+\gamma_2(t)+\gamma_3(t)}f\right]\phi_+^0,
\label{eq:scaled_schrodinger_limit}\\
{\tt i}\hbar\partial_t\phi_-^0
&=\left[+\cfrac{\hbar^2}{2m}e^{\gamma_1(t)-\gamma_3(t)}\Delta
+e^{\gamma_1(t)+\gamma_2(t)+\gamma_3(t)}f\right]\phi_-^0,
\label{eq:negative_scaled_schrodinger_limit}
\end{align}
with $\phi_\pm^0(t_0)=\phi_{\pm,I}^0$. They satisfy $\Pi_\pm\phi_\pm^0=\phi_\pm^0$, where $\Pi_\pm=(\I_N\pm\beta)/2$ are the mass-matrix projectors. No smallness assumption on either initial branch is required.
\end{prop}
\noindent\textbf{Proof.} See \ref{append:scaled_branch_limit} for details. In the proof, we use the symmetric energy-branch decomposition of \cite{mauser}. $\Box$

\medskip

Each limiting equation acts identically on the $N/2$ independent components of its mass-matrix eigenspace. The positive-branch Hamiltonian is the canonical quantization of the nonrelativistic limit of \eqref{eq:rel_bregman_hamiltonian}. The positive-branch equation \eqref{eq:scaled_schrodinger_limit} has the general time-dependent Schr\"odinger form considered by Leng \etal in Quantum Hamiltonian Descent \cite{leng2023quantumhamiltoniandescent} and given by \eqref{eq:intro_quantum_bregman}, with separately scaled kinetic and objective-potential terms. For the Nesterov scaling \eqref{eq:nesterov_scaling}, it becomes
\begin{equation}\label{eq:nesterov_schrodinger_limit}
{\tt i}\hbar\partial_t\phi_+^0
=\left[-\cfrac{\hbar^2}{mt^3}\Delta+\cfrac{t^3}{2}f(\bx)\right]\phi_+^0 \, .
\end{equation}

The negative-branch kinetic term has the opposite sign, while the potential retains its sign. Since the coefficients are real, the componentwise complex conjugate $\eta=(\phi_-^0)^*$ satisfies
\begin{equation}\label{eq:negative_sector_ascent_schrodinger}
{\tt i}\hbar\partial_t\eta
=\left[-\cfrac{\hbar^2}{2m}e^{\gamma_1(t)-\gamma_3(t)}\Delta
-e^{\gamma_1(t)+\gamma_2(t)+\gamma_3(t)}f(\bx)\right]\eta.
\end{equation}
This is the positive-branch Schr\"odinger form with $f$ replaced by $-f$ and initial state $\eta(t_0)=(\phi_{-,I}^0)^*$. Since $|\eta(t)|^2=|\phi_-^0(t)|^2$, the two evolutions have identical position densities for these corresponding initial states. Thus the negative-energy branch provides, in the nonrelativistic limit, the quantum dynamics for maximizing $f$, consistently with \eqref{eq:semiclassical_ascent_flow}. This correspondence does not establish convergence to a maximum, however.

\subsection{Description of the optimization algorithm}\label{subsec:RQBA}

The optimization procedure combines quantum exploration with classical local refinement. The quantum stage evolves a state under the Bregman-scaled Dirac Hamiltonian \eqref{damped_dirac} and uses position measurements to generate candidate points in the objective landscape. 
The candidates are then used as initial conditions for a classical optimizer. We use standard nonrelativistic Nesterov dynamics for this local refinement, although another suitable classical method can be substituted. We refer to this hybrid procedure as the relativistic quantum Bregman algorithm (RQBA). The main steps are summarized below.
\begin{enumerate}
\item[1.] Evolve a normalized initial state $\Psi_0$ under \eqref{damped_dirac} from $t_0>0$ to a chosen finite stopping time $T_{\mathrm{run}}>t_0$. Denote the resulting state by
\begin{equation*}
\Psi_T(\bx):=\Psi(\bx,T_{\mathrm{run}}),
\qquad
\rho_T(\bx):=\sum_{j=1}^{N}|\Psi_{T;j}(\bx)|^2.
\end{equation*}
This evolution can be implemented using the quantum circuits of Section~\ref{sec:Dirac}.
\item[2a.] Estimate the mean position of the final state using
\begin{equation*}
\widetilde{\bx}_T=\langle\Psi_T|\bx|\Psi_T\rangle
=\int_{\R^n}\bx\rho_T(\bx)\,d\bx.
\end{equation*}
This gives a candidate for classical refinement when there is only one extremum. 
\item[2b.] Alternatively, partition $\R^n$ into disjoint regions $\mathcal{R}_\ell$. For each region with nonzero probability, compute its conditional mean:
\begin{equation*}
P_\ell=\int_{\mathcal{R}_\ell}\rho_T(\bx)\,d\bx>0, \qquad \widetilde{\bx}_T^{(\ell)} =\cfrac{1}{P_\ell}\int_{\mathcal{R}_\ell}\bx\rho_T(\bx)\,d\bx.
\end{equation*}
For global minimization, a candidate can be selected by evaluating $f$ classically:
\begin{equation*}
\ell_*\in\operatorname*{argmin}_{\ell:\,P_\ell>0} f(\widetilde{\bx}_T^{(\ell)}), \qquad \widetilde{\bx}_{\mathrm{min}}=\widetilde{\bx}_T^{(\ell_*)} \, .
\end{equation*}
\item[2c.] Alternatively, in the quantum implementation (see Sec. \ref{sec:Dirac} for the explicit construction), measure the position register after quantum evolution \cite{leng2023quantumhamiltoniandescent}. A measurement returns the position $\bx_i$ with probability $p_i=\sum_S|\alpha_{S,i}|^2$. Consequently, positions where the wavefunction is concentrated are more likely to be selected. Repeating the quantum evolution and measurement $K$-times provides a set of possible candidates $\Xi_{K} = \{\bx^{(1)}, \cdots, \bx^{(K)} \}$, with the best candidate given as
\begin{equation}
	\bx_{\mathrm{best}} = \operatorname*{argmin}_{\bx \in \Xi_{K}}
 f(\bx).
\end{equation}
\item[3.] Apply the classical Nesterov algorithm of Section~\ref{subsec:classical_bregman}, or another standard optimizer, starting from $\bx_0=\widetilde{\bx}_T$ for the global mean, $\bx_0=\widetilde{\bx}_{\mathrm{min}}$ for the selected local mean or $\bx_{0} = \bx_{\rm best}$ for the sampling method. Alternatively, refine each regional candidate. Unlike the Dirac evolution in Step 1, this step does not require to solve for a wavefunction on an $n$-dimensional spatial grid.
 \end{enumerate}

\input lyapunov12

\section{Numerical methods for the Dirac equation}\label{sec:num_meth}
The cornerstone of the optimization method sketched in Subsection \ref{subsec:RQBA} for the problem \eqref{min} is the computation to the solution of the $n$-dimensional time-dependent Dirac equation. In this section, we present a numerical scheme for solving \eqref{damped_dirac}. For this purpose, we rely on ideas from \cite{ffg}, where a quantum algorithm for the $3$-dimensional Dirac equation was proposed, and  which was later extended to linear hyperbolic systems in \cite{ffg_lorin}. The quantum algorithm for the Dirac equation, was derived from a Quantum Lattice Boltzmann (QLB) numerical method. Building on the QLB methods and analyses in \cite{cpc2012,succi,jcp2020}, we describe the scheme for the present temporal scalings as a basis for the quantum implementation below.

\subsection{Quantum Lattice Boltzmann numerical scheme}\label{sec:qlb}
We now describe the Quantum Lattice Boltzmann (QLB) scheme for the $n$-dimensional Dirac equation with the scaled Hamiltonian \eqref{damped_dirac}.
The classical QLB method exploits the hyperbolic structure of the Dirac equation \cite{cpc2012,god1,succi}. More specifically, the algorithm is based on (i) a directional operator-splitting strategy and (ii) a finite-volume discretization combined with one-dimensional propagation steps performed at CFL $=1$; see, e.g., \cite{leveque}. 

For this scheme, we set $\gamma_1(t)=0$ in \eqref{damped_dirac}, while the other scaling functions $\gamma_2(t)$ and $\gamma_3(t)$ are kept explicitly. This choice gives a constant transport speed $c$ and allows for exact lattice streaming on a uniform grid, as described below. General time-dependent $\gamma_1(t)$ can be treated using the Fourier scheme in Subsection~\ref{subsubsub:QFT}.

Over a step from $t$ to $t+\Delta t$, with $t\geq t_0>0$, the exact evolution is formally written as
\begin{equation*}
\Psi(\bx,t+\Delta t)
=\mathcal{T}\exp\!\left[-\cfrac{{\tt i}}{\hbar}
\int_t^{t+\Delta t}H_{\mathrm B}(s)\,ds\right]\Psi(\bx,t),
\end{equation*}
where $\mathcal{T}$ denotes time ordering \cite{TOO}. For the first-order scheme, we freeze all time-dependent coefficients at the beginning of the step, $t$. Applying a Lie-Trotter splitting \cite{trotter} to this frozen Hamiltonian gives, for sufficiently regular states and coefficients,
\begin{equation*}
\Psi(\bx,t+\Delta t)
=Q_f(t,\Delta t)Q_m(t,\Delta t)
\left[\prod_{j=1}^{n}Q_j(\Delta t)\right]\Psi(\bx,t)
+\mathcal{O}(\Delta t^2),
\end{equation*}
where the directional product is applied in a fixed order. For $j=1,\ldots,n$, the transport propagator is
\begin{equation}\label{Qj}
Q_j(\Delta t)=\exp(-c\Delta t\alpha_j\partial_j)
=S_jT_j(\Delta t)S_j^\dagger,
\end{equation}
with
\begin{equation}\label{Q1}
T_j(\Delta t)=\exp(-c\Delta t\beta\partial_j),
\qquad S_j=\cfrac{1}{\sqrt{2}}(\beta+\alpha_j).
\end{equation}
The unitary matrices $S_j$ satisfy $S_j^\dagger \alpha_j S_j=\beta$, reducing each directional transport step to translations of the solution. The mass and potential propagators are
\begin{equation}\label{Q2}
\begin{aligned}
Q_m(t,\Delta t)
&=\exp\!\left[-\cfrac{{\tt i}\Delta t}{\hbar}mc^2e^{\gamma_3(t)}\beta\right],\\
Q_f(t,\Delta t)
&=\exp\!\left[-\cfrac{{\tt i}\Delta t}{\hbar}e^{\gamma_2(t)+\gamma_3(t)}f(\bx)\I_N\right].
\end{aligned}
\end{equation}
These factors are unitary for real scaling functions and real $f$.

On a uniform grid with equal spacings $\Delta x_j=\Delta x$, choose $c\Delta t=\Delta x$. Each directional transport factor then becomes an exact one-cell shift, introducing no numerical diffusion. With periodic boundaries, these shifts and the local unitary factors preserve the discrete $L^2$-norm. The grid update is obtained by applying the splitting above to $\widetilde{\Psi}$, initialized at $t_0>0$ by the grid projection of $\Psi_0$.

Under suitable regularity and stability assumptions, the operator splitting gives a global temporal error of order $\Delta t$ on a fixed interval $[t_0,T]$, in addition to spatial representation and initial projection errors. We refer to this scheme as the \textit{Quantum Lattice Boltzmann Dirac Equation} (QLB-DE) scheme.

A second-order time discretization is obtained by evaluating all time-dependent coefficients at the midpoint $t+\Delta t/2$ and using a symmetric Strang composition \cite{strang,ffg}. For example, apply half steps for the potential, mass, and transport directions $1,\ldots,n-1$, a full step for direction $n$, and then the same half steps in reverse order. Each mass and potential factor uses the same midpoint coefficient, with its exponent multiplied by the appropriate half-step duration. Under sufficient regularity, this gives a local temporal error of order $\Delta t^3$ and second-order global temporal accuracy. Exact lattice streaming of the transport half steps requires a compatible grid, for example $\Delta x_j=c\Delta t/2$ in every direction, so that half and full transport steps correspond to one- and two-cell shifts, respectively. This temporal order does not by itself improve the accuracy of the spatial projection.

\subsection{Spectral numerical scheme for translation operators}\label{subsubsub:QFT}

The Fourier approach accommodates the general time-dependent scaling $\gamma_1(t)$ in \eqref{damped_dirac}. As in the first-order scheme of Subsection~\ref{sec:qlb}, we evaluate all temporal coefficients at the beginning of the step. The directional transport propagator is then
\begin{equation*}
Q_j(t,\Delta t)
=\exp\!\left[-ce^{\gamma_1(t)}\Delta t\,\alpha_j\partial_{x_j}\right],
\qquad j=1,\ldots,n.
\end{equation*}
Let $\mathcal{F}_j$ denote the Fourier transform in direction $j$, with convention $\mathcal{F}_j(\partial_{x_j}\Psi)={\tt i}\xi_j\mathcal{F}_j(\Psi)$, where $\xi_j$ is the Fourier variable. The transport step becomes
\begin{equation}\label{eq:fourier_scaled_transport}
Q_j(t,\Delta t)\Psi
=\mathcal{F}_j^{-1}\!\left[
\exp\!\left(-{\tt i}ce^{\gamma_1(t)}\Delta t\,\xi_j\alpha_j\right)
\mathcal{F}_j(\Psi)\right].
\end{equation}
The Fourier transform diagonalizes spatial differentiation, while $S_j$ in \eqref{Q1} diagonalizes the spinor matrix. These transformations can be used together:
\begin{equation*}
\exp\!\left(-{\tt i}ce^{\gamma_1(t)}\Delta t\,\xi_j\alpha_j\right)
=S_j\exp\!\left(-{\tt i}ce^{\gamma_1(t)}\Delta t\,\xi_j\beta\right)S_j^\dagger.
\end{equation*}

For the spatial discretization, we use a periodic computational box and replace the Fourier transforms by discrete Fourier transforms on a uniform grid. The displacement $ce^{\gamma_1(t)}\Delta t$ need not be an integer multiple of the grid spacing. Thus, Fourier propagation permits time-dependent transport coefficients without the exact-streaming constraint of the QLB scheme. Splitting accuracy still constrains the time step, and the spatial grid must resolve the solution. The discrete Fourier transport step is unitary when the transforms are normalized unitarily. The splitting structure is unchanged from Subsection~\ref{sec:qlb}, but for general $\gamma_1(t)$ the mass and potential factors in \eqref{Q2} use $e^{\gamma_1(t)+\gamma_3(t)}$ and $e^{\gamma_1(t)+\gamma_2(t)+\gamma_3(t)}$, respectively. Midpoint evaluation of all coefficients with the symmetric composition described there gives second-order temporal accuracy under the same regularity assumptions. We refer to the resulting scheme, implemented using quantum Fourier transforms, as the \textit{Quantum Fourier Transform Dirac Equation} (QFT-DE) scheme.

Alternatively one could use the $n$-dimensional Fourier transform directly on the full transport operator:
\begin{equation*}
\exp\!\left[-{\tt i}ce^{\gamma_1(t)}\Delta t\,
\boldsymbol{\alpha}\cdot\boldsymbol{\xi}\right].
\end{equation*}
This removes directional transport-splitting error, while splitting error between transport and the local mass and potential terms remains. A related Fourier approach is discussed in \cite{cpc2017}; its full quantum implementation is left for future work.

\section{Quantum algorithm }\label{sec:Dirac}
We construct quantum circuits for the split evolution operators introduced in Section~\ref{sec:num_meth}, extending the three-dimensional Dirac algorithm of \cite{ffg} to arbitrary spatial dimensions. For the QLB-DE implementation, we assume $\gamma_1(t)=0$, while retaining $\gamma_2(t)$ and $\gamma_3(t)$ explicitly. General time-dependent $\gamma_1(t)$ can be accommodated by the QFT-DE.

Throughout the remainder of this section, we assume that $n$ is odd. The case of even $n$ can be treated in a similar way. Since the present work may also be of interest to readers who are not specialists in quantum information theory or quantum algorithms, we provide additional details and definitions that are standard in these fields.

\subsection{General state}

We denote by $|\Psi\rangle$ a state of $\ell$ qubits on a Hilbert space of dimension $L=2^\ell$ and partitioned as
\begin{eqnarray*}
\mathcal{H}_{\ell}=\mathcal{H}_{\ell_{S}}\otimes\Big(\bigotimes_{i=1}^{n}\mathcal{H}_{\ell_i}\Big)
\end{eqnarray*}
where $\mathcal{H}_{\ell_{S}}=(\mathbb{C}^2)^{\otimes \ell_S}$ is the Hilbert space used to label the spinor degrees of freedom. For $n$ denoting the spatial dimension, we recall that $\ell_S=\lfloor (n+1)/2 \rfloor$. Thus, we choose $\ell_{S}$ such that $\mathrm{dim} \, \mathcal{H}_{\ell_{S}} = 2^{\ell_{S}} = N$. 

Each $\mathcal{H}_{\ell_i}\simeq\C^{L_i}$ corresponds to the spatial register in the $i$-th direction with
$
L_i = 2^{\ell_i} \, .
$
Hence, the total number of qubits in the quantum register is $\ell = \ell_S + \sum_{i=1}^n \ell_i$.
Equivalently, the register has a tensor decomposition
\begin{eqnarray*}
\mathcal{H}_{\ell} =  (\mathbb{C}^2)^{\otimes \ell_S} \otimes (\mathbb{C}^2)^{\otimes(\ell-\ell_S)},
\end{eqnarray*}
where the first $\ell_S$ qubits encode the spinor degrees of freedom, while the remaining $\sum_{i=1}^n \ell_i$ qubits encode the spatial positions. In the computational basis, the general state of the quantum register reads
\begin{eqnarray*}
|\Psi\rangle =
\sum_{s_1=0}^1\cdots\sum_{s_{\ell}=0}^1
\alpha_{s_1\cdots s_{\ell}}
\bigotimes_{l=1}^{\ell}|s_l\rangle  \, ,
\end{eqnarray*}
where $\alpha_{s_1\cdots s_{\ell}}$ are the quantum amplitudes
with normalization
\begin{eqnarray*}
\sum_{s_1=0}^1\cdots\sum_{s_{\ell}=0}^1 |\alpha_{s_1\cdots s_{\ell}}|^2=1 \, ,
\end{eqnarray*}
corresponding to the normalization of the spatially discretized spinor. By reindexing the computational basis states according to their binary representation  as detailed in \cite{ffg}, the preceding expression can equivalently be written as
\begin{eqnarray*}
|\Psi\rangle = \sum_{S=0}^{N-1} \sum_{i_1=0}^{L_1-1}\cdots\sum_{i_n=0}^{L_n-1} \alpha_{S,i_1,\cdots,i_n} |S\rangle\otimes |i_1,\cdots,i_n\rangle \, ,
\end{eqnarray*}
with $L=2^\ell=N\prod_{i=1}^n L_i$ and
\begin{eqnarray*}
|S\rangle = |s_1\rangle \otimes \cdots \otimes |s_{\ell_S}\rangle 
\end{eqnarray*}
denotes the spinor register. Therefore, the variable $S$ corresponds to the spinor index while the $(i_k)_{k=1,\cdots,n}$ label the positions on an $n$-dimensional hypercubic lattice. For a uniform grid with cell volume $\Delta V=\prod_{k=1}^n\Delta x_k$, the amplitudes encode the normalized grid approximation:
\begin{equation*}
\alpha_{S,i}=\cfrac{\sqrt{\Delta V}\,\widetilde{\Psi}_{S,i}}
{\left(\Delta V\sum_{S',i'}|\widetilde{\Psi}_{S',i'}|^2\right)^{1/2}},
\end{equation*}
where $i=(i_1,\ldots,i_n)$ and $\widetilde{\Psi}_{S,i}$ denotes the sampled or cell-averaged spinor component. This includes the cell-volume weighting of the discrete $L^2$ norm.

Since $\beta=\sigma_z\otimes\I_{N_2}$, the first spinor qubit labels its eigenvalue: $s_1=0$ corresponds to $+1$ and $s_1=1$ to $-1$. The remaining $\ell_S-1$ spinor qubits label other spinor components.

We now describe the elementary-gate implementation of the spinor rotations $S_j$ and conditional translations $T_j$ defined in \eqref{Q1}, and the mass and potential operators $Q_m$ and $Q_f$ defined in \eqref{Q2}.
\subsection{Rotation operator}
The rotation operator $S_j$, for $j=1,\cdots,n$, reads
\begin{eqnarray*}
S_j=\cfrac{1}{\sqrt{2}}
\begin{pmatrix}
\I_{N_2} & \Sigma_j\\
\Sigma_j & -\I_{N_2} 
\end{pmatrix} \, ,
\end{eqnarray*}
where $S_j^{\dagger}\alpha_jS_j=\beta$. The matrices $\Sigma_j$ satisfy $\Sigma_j^\dagger=\Sigma_j$ and $\Sigma_j^2=\I_{N_2}$ with $N_2=2^{\ell_S-1}$, and are defined in \eqref{Sigm_odd}. For $j=1,\cdots,n$, let us define the controlled-$\Sigma_j$ gate
\begin{eqnarray*}
\textrm{C}(\Sigma_j)=\mathrm{diag}(\I_{N_2},\Sigma_j),
\end{eqnarray*}
such that
\begin{eqnarray*}
\textrm{C}(\Sigma_j)(|c\rangle|\Psi\rangle)=
\begin{cases}
|0\rangle|\Psi\rangle, & c=0,\\
|1\rangle(\Sigma_j|\Psi\rangle), & c=1.
\end{cases}
\end{eqnarray*}
Let $H_{N_2}=H\otimes\I_{N_2}$ denote the Hadamard gate acting on the control qubit only. Then, generalizing \cite{ffg}, we easily get
\begin{eqnarray*}
S_j=\textrm{C}(\Sigma_j)\,(H\otimes\I_{N_2})\,\textrm{C}(\Sigma_j),
\end{eqnarray*}
which acts on the subspace $\mathcal{H}_{\ell_S}$ of dimension $N=2^{\ell_S}$. We refer to \ref{append2}, for the decomposition in the elementary gates of $\textrm{C}(\Sigma_j)$ and $\Sigma_j$.

\subsection{Translation operator}
For the QLB-DE with $\gamma_1(t)=0$, the transport Hamiltonian $-{\tt i}\hbar c\balpha\cdot\nabla$ is implemented through the rotations $S_j$ and conditional translations $T_j$ in \eqref{Qj}. In direction $j=1,\ldots,n$, let $l=c\Delta t/\Delta x_j$ be a positive integer. The operator $T_j(\Delta t)=\exp(-c\Delta t\beta\partial_j)$ acts on the first spinor qubit and the position register as
\begin{equation*}
\begin{aligned}
T_j(\Delta t)\bigl(|0\rangle\otimes|i_j\rangle\bigr)
&=|0\rangle\otimes|i_j\oplus l\rangle,\\
T_j(\Delta t)\bigl(|1\rangle\otimes|i_j\rangle\bigr)
&=|1\rangle\otimes|i_j\ominus l\rangle,
\end{aligned}
\end{equation*}
with all other qubits unchanged. The first spinor qubit labels the components $\phi$ ($|0\rangle$) and $\chi$ ($|1\rangle$), conventionally called the large and small components, respectively. Here $\oplus$ and $\ominus$ denote addition and subtraction modulo $L_j$, corresponding to periodic boundaries. The signs agree with the eigenvalues $+1$ and $-1$ of $\beta$: the positive component evolves as $\psi_+(x_j)\mapsto\psi_+(x_j-c\Delta t)$, so its encoded basis states shift toward increasing grid indices. At CFL $=1$, $l=1$.

The conditional shifts can be decomposed into elementary gates as described in \cite{laforest,efficient}; corresponding circuits are given in Fig.~2 of \cite{ffg} and in \cite{ffg_lorin}.

Another method is based on the quantum Fourier transform \cite{QFT} to implement the translation operators. For direction $j$, the circuit sequentially applies $S_j^\dagger$, the Fourier transform $\mathcal{F}_j$ on the position register with a conditional phase
\begin{equation*}
|s_1\rangle|k\rangle\longmapsto
 e^{-{\tt i}(-1)^{s_1}d\xi_k}|s_1\rangle|k\rangle,
\qquad d=ce^{\gamma_1(t)}\Delta t,
\end{equation*}
and then $\mathcal{F}_j^{-1}$ and $S_j$. Here $\xi_k$ is the signed discrete Fourier frequency, with the Fourier convention of Subsection~\ref{subsubsub:QFT}. The phase has opposite signs for $s_1=0$ and $s_1=1$, reflecting the eigenvalues $+1$ and $-1$ of $\beta$ and implementing the opposite propagation directions of the two components in the rotated spinor basis. The conditional phase is implemented by controlled rotations between the frequency-register qubits and the first spinor qubit. 

\subsection{Mass operator}
Since $\beta=\sigma_z\otimes\I_{N_2}$, the mass propagator in \eqref{Q2} is implemented by a single rotation:
\begin{equation*}
Q_m(t,\Delta t)
=R_z\!\left(\cfrac{2mc^2\Delta t}{\hbar}e^{\gamma_1(t)+\gamma_3(t)}\right)
\otimes\I_{N_2},
\qquad R_z(\theta)=\exp(-{\tt i}\theta\sigma_z/2).
\end{equation*}
The rotation acts on the first spinor qubit, which labels the components $\phi$ and $\chi$; all other spinor and spatial qubits are unchanged. In the second-order scheme, the scaling functions are evaluated at the full-step midpoint, and each rotation uses its substep duration.

\subsection{Potential operator}

The potential operator acts diagonally on the position register and as the identity on the spinor register. Writing $i=(i_1,\ldots,i_n)$ and $f_i=f(\bx_i)$, we have
\begin{equation*}
Q_f(t,\Delta t)\bigl(|S\rangle\otimes|i\rangle\bigr)
=\exp\!\left[-\cfrac{{\tt i}\Delta t}{\hbar}
e^{\gamma_1(t)+\gamma_2(t)+\gamma_3(t)}f_i\right]|S\rangle\otimes|i\rangle.
\end{equation*}
As for the mass operator, the second-order scheme uses the full-step midpoint to evaluate the scaling functions and the appropriate substep duration in the phase.

At each time step, the scalar factor $\Delta t\,e^{\gamma_1(t)+\gamma_2(t)+\gamma_3(t)}/\hbar$ is computed classically and incorporated into the phase-rotation angles. Thus, only the position-dependent value $f_i$ is evaluated coherently, without an additional quantum register for the temporal factor. The numerical precision of this factor and the synthesized rotations is chosen to meet the prescribed phase-error tolerance.

An implementation reversibly evaluates $f_i$ to a chosen precision in an ancillary register, applies the corresponding phase through controlled rotations or phase kickback, and uncomputes the function value to return the ancillary register to its initial state. Efficient implementation therefore requires an efficient reversible representation or oracle for $f$; diagonal structure alone does not ensure an efficient circuit. \ref{append3} describes the underlying phase implementation. 

\subsection{Quantum algorithm for $\langle\widehat{\bx}\rangle$ evaluation}

For a normalized quantum state encoded on a spatial grid,
\begin{equation*}
	|\Psi\rangle=\sum_{S,i}\alpha_{S,i}|S\rangle|i\rangle,
\end{equation*}
where $i$ labels the grid point $\bx_i$ and $S$ denotes the spinor component, the expectation value of the position operator is
\begin{equation*}
	\langle\widehat{\bx}\rangle
	=\sum_{S,i}\bx_i|\alpha_{S,i}|^2.
\end{equation*}
Measuring the position register yields $i$ with probability
$p_i=\sum_S|\alpha_{S,i}|^2$.
Repeating the state preparation, evolution, and measurement
$K$ times, the mean position can be estimated as
\begin{equation*}
	\langle\widehat{\bx}\rangle
	\approx \frac{1}{K}\sum_{k=1}^{K}\bx_{i_k},
\end{equation*}
where $i_k$ denotes the outcome of the $k$th measurement.
For a fixed statistical error $\varepsilon$, this direct sampling method yields the scaling $ K = \mathcal{O}(\varepsilon^{-2})$.

Quantum amplitude estimation (QAE)
\cite{Brassard2002} offers a quadratic improvement on this scaling. For each coordinate, the position is
first rescaled to $[0,1]$ and encoded into an ancilla
measurement probability. QAE then yields a scaling of $K = \mathcal{O}(\varepsilon^{-1})$  compared with $\mathcal{O}(\varepsilon^{-2})$
for direct sampling.
However, QAE requires coherent access to the
state-preparation and evolution circuit and its inverse,
together with the ancilla-encoding operation.
These scalings refer to the number of circuit calls
and do not account for the elementary-gate cost
of implementing the corresponding circuits.

\subsection{Computational scaling of the Dirac solver}
Let us discuss the computational cost of the above quantum algorithms by comparing with a grid based classical algorithm, in the spirit of Section C of \cite{ffg}. Denoting by $N_{\rm grid}=\prod_{i=1}^n L_i$
the total number of grid points, with $L_i=2^{\ell_i}$ and $i=1,\ldots,n$, the number of quantum gates required for the translation operators after $N_t$ time steps scales as $N_t\,\mathrm{poly}(\ell_1,\ldots,\ell_n)$. The rotation operators cost $O(n^2)$ per time step, hence $O(N_tn^2)$ over the full evolution. These complexity estimates assume efficient quantum state preparation and efficient implementation of the mass, and potential operators. In particular, the potential $f(\bx)$ must admit an efficient quantum representation or oracle implementation; otherwise, the cost of loading arbitrary values of $f$ on the spatial grid may naturally eliminate the computational advantage.

For simplicity, assume that the same number of grid points is used in each spatial direction, $L_i=M$ with $i=1,\ldots,n,$ so that $N_{\rm grid}=M^n$.  For a standard cell-centered finite-volume discretization on a fixed physical domain, the CFL condition gives $\Delta x_i=c\Delta t$. Typically, for a fixed final physical time, we have $T$, $N_t=T/\Delta t=O(M)=O\big(N_{\rm grid}^{1/n}\big)$. Combining these results and since $\ell_i=\log_2 L_i=\log_2 M$, the total cost is given by
\begin{eqnarray*}
  C_{\rm quantum}=O\big(N_{\rm grid}^{1/n}\,\mathrm{poly}\big(n,\log_2 N_{\rm grid}\big) \big) \, .
  \end{eqnarray*}

By contrast, a direct classical implementation of the QLB scheme requires updating all $N_{\rm grid}$ spatial degrees of freedom at each time step, for every spinor components. Therefore, we have that
\begin{eqnarray*}
  C_{\rm classical}=O\big(nN_t N N_{\rm grid} \big)=O\big(n N N_{\rm grid}^{1+1/n} \big) \, .
\end{eqnarray*}
Here, the cost of rotation operators is the same as the translation operators.

We now express these estimates in terms of the numerical accuracy. For a QLB scheme of order \mbox{$q\geq 1$}, the global discretization error satisfies $\varepsilon_{\rm D}=O(\Delta t^q)$. Since we assumed \mbox{$\Delta t=O(M^{-1})$}, we obtain \mbox{$\varepsilon_{\rm D}=O(M^{-q})=O\big(N_{\rm grid}^{-q/n}\big)$}. Equivalently, \mbox{$M=O\big(\varepsilon_{\rm D}^{-1/q}\big)$}
and therefore $N_t=O\big(\varepsilon_{\rm D}^{-1/q}\big)$. The quantum gate complexity then becomes
\begin{eqnarray*}
  C_{\rm quantum}^{\varepsilon_{\rm D}}=O\big(\varepsilon_{\rm D}^{-1/q}\,\mathrm{poly}\big(n,\log_2(\varepsilon_{\rm D}^{-1/q})\big)\big) \, .
\end{eqnarray*}
For the corresponding direct classical solver, one has
\begin{eqnarray*}
C_{\rm classical}^{\varepsilon_{\rm D}} =O\big(n N\varepsilon_{\rm D}^{-(n+1)/q} \big) \, .
\end{eqnarray*}
These estimates indicate a potential computational advantage of the quantum implementation over the direct classical grid-based Dirac solver. Under the efficient-implementation assumptions above, the quantum evolution cost is polynomial in $n$ at fixed $M$ and $N_t$, whereas it is exponential in $n$ for the classic algorithm. Extending this comparison to fixed numerical accuracy additionally requires control of the dimension dependence of the discretization-error constants and the regularity of the solution.

For the QFT-based implementation, the evolution cost remains $N_t$ times the cost of one split step. Both directional QLB and QFT schemes contain $n$ transport steps; their costs differ through the implementation of each directional propagator, rather than an additional dimension factor specific to QFT. Under the efficient-implementation assumptions stated above, the QFT gate count is $N_t\,\mathrm{poly}(n,\ell_1,\ldots,\ell_n)$ at fixed gate precision. We retain $N_t$ explicitly because Fourier propagation does not require the lattice-streaming relation $c\Delta t=\Delta x$, so the QLB scaling $N_t=O(M)$ does not automatically apply.

\subsection{Overall computational cost of the RQBA}
In this subsection, we compare the theoretical computational cost of i) the direct Nesterov algorithm (NA), ii) the Classical RQBA (C-RQBA), which refers to the RQBA using only classical solvers (for the Dirac equation solver and estimating the mean position), and iii) the Quantum RQBA (Q-RQBA) as described in Subsection \ref{sec:Dirac}, for minimizing $f:\R^n\to\R$, using the data defined in Table \ref{tab:rqna_notation}.

\begin{table}[ht]
\centering
\caption{Notation in computational complexity analysis}
\label{tab:rqna_notation}

\begin{tabular}{ll}
\hline
\textrm{Quantity} & \textrm{Definition} \\
\hline
$n$ & Dimension of optimization problem \\

$N=2^{1 + \lfloor n/2 \rfloor}$ & Spinor dimension \\

$M$ & Number of grid points in each dimension \\

$N_{\rm grid}=M^n$ & Total number of spatial grid points \\

$N_t$ & Total number of time steps for the Dirac-equation solver \\

$N_t^{(\textrm{RQBA})}$ & Number of classical refinement iterations of the RQBA \\

$N_t^{(\textrm{NA})}$ & Number of iterations of the direct NA \\

$\varepsilon$ & Statistical error on mean coordinate \\

$C_{\textrm{NA}}$ & Computational cost of the direct NA \\

$C_{\textrm{C-RQBA}}$ & Computational cost of the classical RQBA \\

$C_{\textrm{Q-RQBA}}$ & Computational cost of the quantum RQBA \\

\hline
\end{tabular}

\end{table}

Here $C_{\rm quantum}$ denotes the Dirac evolution cost obtained in Section~6.7. Estimating all $n$ rescaled mean coordinates to additive accuracy $\varepsilon$ by coordinatewise QAE costs \\ $O\!\left(n(C_{\rm prep}+C_{\rm quantum}+C_{\rm aux})/\varepsilon\right)$, at fixed success probability per coordinate, where $C_{\rm prep}$ and $C_{\rm aux}$ denote state preparation and QAE overhead per call. This cost also takes into account that fact that the Dirac evolution is performed many times.

The following estimates consider the global-mean variant of the RQBA (2a), followed by classical refinement. The ``ideal'' computational costs of NA, C-RQBA and Q-RQBA can be detailed in Table \ref{tab:rqna_costs}, and the overall cost of the three approaches is summarized in the following proposition.

\begin{table}[ht]
\centering
\caption{Computational complexity of the direct Nesterov algorithm (NA), classical RQBA (C-RQBA), and quantum RQBA (Q-RQBA).}
\label{tab:rqna_costs}
\renewcommand{\arraystretch}{1.4}
\begin{tabular}{|c|c|c|}
\hline
\textbf{Algorithm} & \textbf{Computational component} & \textbf{Complexity} \\

\hline
\multirow{1}{*}{NA} & Nesterov iteration & $\mathcal{O}\big(nN_t^{(\textrm{NA})}\big)$ \\

\hline
\multirow{3}{*}{C-RQBA} & Dirac equation solver & $\mathcal{O}\big(n N_t N N_{\rm grid}\big)$ \\

\cline{2-3}
& Mean-position evaluation & $\mathcal{O}\big(nN N_{\rm grid}\big)$ \\

\cline{2-3}
& Nesterov-like optimization & $\mathcal{O}\big(nN_t^{(\textrm{RQBA})}\big)$ \\

\hline
\multirow{3}{*}{Q-RQBA} & Quantum Dirac equation solver & $C_{\rm quantum}$ \\

\cline{2-3}
& Mean-position estimation & $\mathcal{O}\big(n(C_{\rm prep}+C_{\rm quantum}+C_{\rm aux})/\varepsilon\big)$ \\

\cline{2-3}
& Nesterov-like optimization & $\mathcal{O}\big(nN_t^{(\textrm{RQBA})}\big)$ \\

\hline
\end{tabular}

\end{table}

\begin{prop}[Computational complexity of NA and RQBA]\label{prop}

Let $f:\R^n\to\R$ be the objective function, and let the notation used in the computational complexity analysis be defined in Table \ref{tab:rqna_notation}. Under the computational models described above, and assuming efficient quantum state preparation and implementation of the required quantum operators, the total computational costs of the NA, the C-RQBA, and the idealized Q-RQBA are, respectively,

\begin{align*}
C_{\textrm{NA}} &= \mathcal{O}\big(nN_t^{(\textrm{NA})}\big), \\
C_{\textrm{C-RQBA}} &= \mathcal{O}\big(n N_t N N_{\rm grid} + (N+n) N_{\rm grid} + nN_t^{(\textrm{RQBA})} \big),\\
C_{\textrm{Q-RQBA}} &= \mathcal{O}\big( n(C_{\rm prep}+C_{\rm quantum}+C_{\rm aux})/\varepsilon  + nN_t^{(\textrm{RQBA})} \big) \, .
\end{align*}

\end{prop}

This comparison highlights the potential computational advantage of the Q-RQBA for high-dimensional spatial discretizations in comparison with C-RQBA, which is not practically realistic for large $n$. Indeed, a direct classical discretization involves $N_{\rm grid}$ spatial degrees of freedom, whereas the corresponding quantum spatial register requires only $\mathcal{O}(n\log M)$ qubits. This potential advantage assumes that quantum state preparation, Dirac evolution, and mean-position estimation can be implemented efficiently. Moreover, for nonconvex objective functions, the direct NA may converge to a local minimizer depending on the initial state, whereas the RQBA is designed to exploit the global-search properties of the underlying Dirac dynamics. Additionally we expect $N_t^{(\textrm{RQBA})}\ll N_t^{(\textrm{NA})}$, as observed in the numerical experiments, see Section \ref{sec:num}.

\input num12

\FloatBarrier
\section{Conclusion}\label{sec:conclusion}

In this article, we introduced a relativistic deformation of the Euclidean Bregman Lagrangian and a corresponding Dirac-type quantum model. The positive-energy semiclassical dynamics reproduces the classical relativistic Bregman flow, while the nonrelativistic limits connect the two energy branches to Schrödinger dynamics associated with minimization and maximization. We also introduced quantum lattice Boltzmann and Fourier-based implementations of the time-dependent Dirac evolution for an efficient quantum implementation.

Under the assumption that the potential can be prepared and evaluated efficiently, these quantum implementations offer a favorable dimensional scaling compared with direct classical grid-based simulation. Their use within a hybrid optimization procedure remains exploratory: the numerical examples consider only low dimensional problems and illustrate candidate generation and subsequent classical refinement, but do not demonstrate an end-to-end quantum advantage yet. Further work should quantify optimization success probabilities, characterize the role of branch coupling, and compare the complete procedure with classical and nonrelativistic quantum methods.


\input App-proof12

\input App-experiment12

\bibliographystyle{unsrt}
\bibliography{refs}

\end{document}

%% file: lyapunov12.tex
\section{Convergence of the Generalized Bregman-Nesterov algorithm in the convex case}\label{sec:convergence}
We analyze the convergence of the proposed algorithm following the strategy developed in \cite{leng2023quantumhamiltoniandescent}, in the case of a convex functional $f$. 

\subsection{Mathematical setting}
Let $f:\R^n\to\R$ be a $C^1$ convex function with a unique minimizer $\bx^*$. We consider the time-dependent Dirac equation
\begin{equation}
{\tt i} \hbar \partial_t \Psi = H_{\textrm{B}}\Psi,
\end{equation}
where the Hamiltonian reads
\begin{equation*}
 H_{\textrm{B}} = -{\tt i} \hbar c e^{\gamma_1(t)}\balpha\cdot\nabla +mc^2 e^{\gamma_1(t)+\gamma_3(t)}\beta +e^{\gamma_1(t)+\gamma_2(t)+\gamma_3(t)}f(\widehat{\bx})\I_N \, ,
\end{equation*}
where $\gamma_i$ are smooth functions. Equivalently, with $\widehat{\bP}=-{\tt i}\hbar\nabla$,
\begin{equation*}
 H_{\textrm{B}} =A(t)\balpha\cdot\widehat{\bP}+M(t)\beta+V(t)f(\widehat{\bx})\I_N \, ,
\end{equation*}
where
\begin{equation}
 A(t)=ce^{\gamma_1(t)},\qquad M(t)=mc^2e^{\gamma_1(t)+\gamma_3(t)},\qquad V(t)=e^{\gamma_1(t)+\gamma_2(t)+\gamma_3(t)} \, .
 \label{eq:AMV}
\end{equation}
The Dirac matrices satisfy
\begin{equation*}
 \{\alpha_j,\alpha_k\}=2\delta_{jk}\I_N, \qquad \{\alpha_j,\beta\}=0,
 \qquad \beta^2=\I_N \,  .
\end{equation*}

For notational simplicity, we translate the minimizer to the origin and subtract the minimum value, so that $\bx^*=\boldsymbol{0}$ and $f(\bx^*)=0$. The general case follows by replacing $\bx$ by $\bx-\bx^*$ and $f$ by $f-f(\bx^*)$. By convexity, we have
\begin{equation*}
 f(\bx)\leq \bx \cdot\nabla f(\bx) \, .
\end{equation*}
Most of the proofs below, we rely on Heisenberg's identity: for a time-dependent self-adjoint observable $\widehat{O}(t)$:
\begin{equation*}
 \cfrac{d}{dt}\langle \widehat{O}(t)\rangle = \left\langle \cfrac{d}{dt}\widehat{O}(t)\right\rangle +\left\langle\cfrac{{\tt i}}{\hbar}[H_{\textrm{B}},\widehat{O}(t)]\right\rangle \, .
\end{equation*}
where $\langle\widehat{O}\rangle:=\langle \Psi,\widehat{O}\Psi\rangle$.  
\subsection{A non-monotone Lyapunov candidate}
Inspired by \cite{leng2023quantumhamiltoniandescent}, we start by defining the following Lyapunov candidate:
\begin{equation}
 W_{\textrm{B}}(t) :=\cfrac{1}{2}\langle \widehat{\bJ}^2\rangle +e^{\gamma_2(t)}\langle f(\widehat{\bx})\rangle \, ,
 \label{eq:WB}
\end{equation}
with $\widehat{\bJ}^2:=\sum_{j=1}^n \widehat{J}_j^2$, where
\begin{equation*}
 \widehat{J}_j(t)=\widehat{x}_j+\lambda(t)\alpha_j, \qquad j=1,\ldots,n \, ,
\end{equation*}
for some scalar function $\lambda$. Since each $\widehat{J}_j$ is self-adjoint, $\widehat{\bJ}^2\geq 0$.
Moreover, because $\widehat{x}_j$ commutes with $\alpha_j$ and $\alpha_j^2=\I_N$,
\begin{equation*}
 \cfrac{1}{2}\widehat{\bJ}^2 =\cfrac{1}{2}|\widehat{\bx}|^2+\lambda(t)\,\widehat{\bx}\cdot\balpha  +\cfrac{n}{2}\lambda^2(t)\I_N \, .
\end{equation*}
Notice that the second term in \eqref{eq:WB} is the same potential-energy weighting that leads to the $e^{-\gamma_2(t)}$ optimization rate in the Schr\"odinger argument.
\begin{lemma}
Assume that $\lambda(t) = -c \int^t_0 e^{\gamma_1}$. Then the derivative of $W_{\textrm{B}}$ is given by
\begin{equation}
  \left.
  \begin{array}{lcl}
 \dot W_{\textrm{B}}(t) & = &\dot\gamma_2(t)e^{\gamma_2(t)}\langle f\rangle +A(t)e^{\gamma_2(t)}\langle\balpha\cdot\nabla f\rangle +\cfrac{{\tt i} A(t)\lambda(t)}{\hbar} \left\langle \sum_{j,k}\widehat{x}_j[\alpha_k,\alpha_j]\widehat{\bP}_k \right\rangle \\
 & & + \cfrac{2{\tt i} M(t)\lambda(t)}{\hbar}\langle\beta\balpha\cdot\widehat{\bx}\rangle \, .
  \end{array}
  \right.
 \label{eq:WBderivative}
\end{equation}
\end{lemma}
Unfortunately, this lemma does not allow us to conclude the monotonicity of $W_{\textrm{B}}$.

\medskip

We omit the technical proof, since the resulting identity does not establish monotonicity.
\subsection{Convergence in the nonrelativistic regime}
In order to prove the convergence of the algorithm, additional assumptions are necessary. Specifically, we first consider the positive-energy reduction of the Hamiltonian 
\begin{equation*}
 H_{\textrm{B}}=c e^{\gamma_1(t)}\balpha\cdot\widehat{\bP} +mc^2e^{\gamma_1(t)+\gamma_3(t)}\beta +e^{\gamma_1(t)+\gamma_2(t)+\gamma_3(t)}f(\widehat{\bx})\I_N, \qquad \widehat{\bP}=-{\tt i}\hbar\nabla \, .
\end{equation*}
The positive eigenvalue of the rescaled free part,  $c e^{-\gamma_3(t)}\balpha\cdot\widehat{\bP}+mc^2\beta$, is given by
\begin{equation*}
 E(\bP,t)=\sqrt{m^2c^4+c^2e^{-2\gamma_3(t)}|\bP|^2}.
\end{equation*}
After positive-energy diagonalization (e.g., a Foldy--Wouthuysen or microlocal band reduction), and neglecting higher-order band-reduction corrections, $H^{+}_{\textrm{B}}$, the scalar positive-band Hamiltonian after removal of the rest-energy phase is defined by
\begin{equation}\label{eq:Hplus}
H^{+}_{\textrm{B}}=e^{\gamma_1(t)+\gamma_3(t)} \left(E(\widehat{\bP},t)-mc^2+e^{\gamma_2(t)}f(\widehat{\bx})\right) \, .
\end{equation}
Next, we define $H_{\textrm{NR}}$, the nonrelativistic Hamiltonian
\begin{equation}
 H_{\textrm{NR}} =e^{\gamma_1(t)-\gamma_3(t)}\cfrac{\widehat{\bP}^2}{2m} +e^{\gamma_1(t)+\gamma_2(t)+\gamma_3(t)}f(\widehat \bx) \, ,
\end{equation}
The relativistic remainder is defined by
\begin{equation}\label{eq:Rdef}
R^+_{\textrm{c}}=H^+_{\textrm{B}}-H_{\textrm{NR}} \, .
\end{equation}
By abuse of notation, we denote $R^+_{\textrm{c}}(t,\bP)$ the symbol of the operator $R^+_{\textrm{c}}(t,\widehat{\bP})$
\begin{equation*}
 R^+_{\textrm{c}}(t,\bP)=e^{\gamma_1(t)+\gamma_3(t)} \Big(\sqrt{m^2c^4+c^2e^{-2\gamma_3(t)}|\bP|^2} -mc^2-\cfrac{e^{-2\gamma_3(t)}|\bP|^2}{2m}\Big) \, .
\end{equation*}
Equivalently,
\begin{equation*}
R^+_{\textrm{c}}(t,\bP)=e^{\gamma_1(t)+\gamma_3(t)}mc^2 \Big(\sqrt{1+z}-1-\cfrac{z}{2}\Big), \,\, \hbox{ where } \,\, z=\cfrac{e^{-2\gamma_3(t)}|\bP|^2}{m^2c^2} \, .
\end{equation*}
For $z\geq 0$,
\begin{equation*}
 \big|R^+_{\textrm{c}}(t,\bP)\big|\leq \cfrac{e^{\gamma_1(t)-3\gamma_3(t)}}{8m^3c^2}|\bP|^4 \, .
\end{equation*}
Similarly, 
\begin{equation*}
 \nabla_{\bP}R^+_{\textrm{c}}(t,\bP) =\cfrac{e^{\gamma_1(t)-\gamma_3(t)}}{m}\bP \Big(\cfrac{1}{\sqrt{1+e^{-2\gamma_3(t)}|\bP|^2/(m^2c^2)}}-1\Big) \, ,
\end{equation*}
so that
\begin{equation}\label{eq:gradRbound}
 \big| \nabla_{\bP}R^+_{\textrm{c}}(t,\bP)\big| \leq \cfrac{e^{\gamma_1(t)-3\gamma_3(t)}}{2m^3c^2}|\bP|^3 \, .
\end{equation}
Hence, for fixed momentum $\bP$, $R^+_{\textrm{c}} = O(c^{-2})$.
\medskip

We define the following Lyapunov functional:
\begin{equation}
 W_{\textrm{NR}}(t) :=\cfrac{m}{2}\langle \widehat{\bJ}^2\rangle +e^{\gamma_2(t)}\langle f(\widehat{\bx})\rangle \, ,
 \label{eq:WNR}
\end{equation}
where 
\begin{equation*}
\widehat{\bJ}=\widehat{\bx}+\cfrac{e^{-\gamma_3(t)}}{m}\widehat{\bP} \, .
\end{equation*}
We obtain the following result.
\begin{lemma}[Exact nonrelativistic Lyapunov identity]\label{prop:nr}
We consider the following equation ${\tt i}\hbar\partial_t\psi=H_{\textrm{NR}}\psi$, with sufficient regular solutions to justify the commutators. Under the following scaling conditions
\begin{equation}\label{eq:scaling}
 \dot\gamma_3(t)=e^{\gamma_1(t)},  \,\, \dot\gamma_2(t)\leq e^{\gamma_1(t)} \, ,
\end{equation}
we have
\begin{equation*}
 \dot W_{\textrm{NR}}(t) \leq  0 \, .
\end{equation*}
\end{lemma}
\noindent{\bf Proof.} The Heisenberg equations for $H_{\textrm{NR}}$ read
\begin{equation*}
 \dot{\widehat{\bx}} = \cfrac{{\tt i}}{\hbar}[H_{\textrm{NR}},\widehat{\bx}]=e^{\gamma_1(t)-\gamma_3(t)}\cfrac{\widehat{\bP}}{m}, \qquad \dot{\widehat{\bP}}=\cfrac{{\tt i}}{\hbar}[H_{\textrm{NR}},\widehat{\bP}]=-e^{\gamma_1(t)+\gamma_2(t)+\gamma_3(t)}\nabla f(\widehat{\bx}) \, .
\end{equation*}
Writing $s(t)=e^{-\gamma_3(t)}/m$, we have $\dot s(t)=-(e^{-\gamma_3(t)}/m)\dot\gamma_3(t)=-e^{\gamma_1(t)-\gamma_3(t)}/m$. Hence, the free-transport contribution in $\dot{\widehat{\bJ}}$ cancels under \eqref{eq:scaling}.\\
Next, expanding $d\langle |\bJ|^2\rangle/dt$ with symmetrized products, and adding the Heisenberg derivative of $e^{\gamma_2(t)}\langle f(\widehat{\bx})\rangle$, the terms involving $\widehat{\bP}\cdot\nabla f$ cancel exactly, leading to 
\begin{equation*}
 \dot W_{\textrm{NR}}(t) =e^{\gamma_2(t)} \Big( \dot\gamma_2(t)\langle f(\widehat{\bx})\rangle -e^{\gamma_1(t)}\langle \widehat{\bx}\cdot\nabla f(\widehat{\bx})\rangle \Big) \, .
\end{equation*}
Next, the convexity of $f$ and using $f(\boldsymbol{0})=0$, we get
\begin{equation*}
 \dot W_{\textrm{NR}}(t) \leq  e^{\gamma_1(t)+\gamma_2(t)}  \langle f(\widehat{\bx})-\widehat{\bx}\cdot\nabla f(\widehat{\bx})\rangle\leq 0 \, .
\end{equation*}
This concludes the proof. $\Box$

\medskip

We next consider the convergence for the positive-energy case.
\begin{theo}[Positive-energy convergence with an accumulated relativistic error]\label{thm:main}
Consider the positive-energy scalar equation
\begin{equation}
{\tt i}\hbar\partial_t\psi=H^{+}_{\textrm{B}} \psi \, ,
\end{equation}
where $H^{+}_{\textrm{B}} = H_{\textrm{NR}}+R^+_{\textrm{c}}$.

\medskip 

Assume that i) $f\in C^1(\R^n)$ is convex, $f(\bx^*)=0$, and $\bx^*$ is its unique minimizer, ii) the scaling conditions \eqref{eq:scaling} hold, and iii) $\psi$ is a sufficiently regular normalized solution of the positive-energy scalar equation with $\psi(\cdot,t)\in H^3(\R^n)$ and $f(\widehat{\bx})\psi(\cdot,t)\in H^1(\R^n)$, and iv) the integrability condition \eqref{eq:integrablecondition} holds with a bound independent of $c$. Then, for some constant $C>0$ independent of $c$ and $t$, we have
\begin{equation}\label{eq:rate}
\langle f(\widehat{\bx})\rangle-f(\bx^*) \leq \Big(W_{\textrm{NR}}(0)+\cfrac{C}{c^2}\Big)e^{-\gamma_2(t)} \, .
\end{equation}
\end{theo}
The proof is presented assuming that $\bx^*=\boldsymbol{0}$. The extension to arbitrary $\bx^*$ is obtained by replacing $\bx-\bx^*$, and $f$ by $f-f(\bx^*)$.

\medskip

\noindent{\bf Proof.}  We first we notice that, since $R_{\textrm{c}}^{+}$ depends only on $\widehat{\bP}$, we get
\begin{equation*}
 \cfrac{{\tt i}}{\hbar}[R^+_{\textrm{c}},\widehat{J}_j]=\partial_{P_j}R^+_{\textrm{c}},
\end{equation*}
and hence
\begin{equation*}
\cfrac{{\tt i}}{\hbar}\big[R^+_{\textrm{c}},\cfrac{m}{2}\widehat{\bJ}^2\big] =\cfrac{m}{2}\sum_{j=1}^n \big\{\widehat{J}_j,\partial_{P_j}R^+_{\textrm{c}}\big\} \, .
\end{equation*}
Therefore the reference Lyapunov functional satisfies the exact identity
\begin{equation}\label{eq:master}
   \dot W_{\textrm{NR}}(t) =e^{\gamma_2(t)} \left[ \dot\gamma_2(t)\langle f(\widehat{\bx})\rangle -e^{\gamma_1(t)}\langle \widehat{\bx}\cdot\nabla f(\widehat{\bx})\rangle \right] +\mathcal{E}_c(t) \, ,
\end{equation}
where
\begin{eqnarray*}
\mathcal{E}_c(t) := \cfrac{m}{2} \sum_{j=1}^n \left\langle \left\{\widehat{J}_j,\partial_{P_j}R^+_{\textrm{c}}(t,\widehat{\bP})\right\} \right\rangle +\cfrac{e^{\gamma_2(t)}}{\hbar} \left\langle {\tt i}[R^+_{\textrm{c}}(t),f(\widehat{\bx})]\right\rangle \, .
\end{eqnarray*}
Hence, by convexity, we have
\begin{equation}\label{eq:Wineq}
 \dot W_{\textrm{NR}}(t)\leq \mathcal E_c(t) \, .
\end{equation}
Next, setting 
\begin{equation}\label{eq:Ac}
A_c(t):=\int_0^t \max\{\mathcal E_c(s),0\} \,ds \, ,
\end{equation}
we obtain from \eqref{eq:Wineq}
\begin{equation*}
 W_{\textrm{NR}}(t)\leq W_{\textrm{NR}}(0)+A_c(t) \, .
\end{equation*}
Since $\widehat{\bJ}^2\geq 0$,
\begin{equation*}
 e^{\gamma_2(t)}\langle f(\widehat{\bx})\rangle \leq W_{\textrm{NR}}(t) \, .
\end{equation*}
Combining the two inequalities yields
\begin{equation*}
\langle f(\widehat{\bx})\rangle-f({\boldsymbol 0}) \leq e^{-\gamma_2(t)}\bigl(W_{\textrm{NR}}(0)+A_c(t)\bigr) \, .
\end{equation*}
This directly leads to 
\begin{equation}\label{eq:rate0}
\langle f(\widehat{\bx})\rangle-f(\boldsymbol{0}) \leq \bigl(W_{\textrm{NR}}(0)+\sup_{t\geq 0}A_c(t)\bigr)e^{-\gamma_2(t)} \, .
\end{equation}
The following step of the proof consists in estimating $\sup_{t\geq 0}A_c(t)$. To this end, we first notice that in $\mathcal{E}_c$:
\begin{equation}\label{eq:firsterr}
 \left|\cfrac{m}{2}\sum_j \left\langle\{\widehat{J}_j,\partial_{P_j}R^+_{\textrm{c}}\}\right\rangle \right| \leq m\|\widehat{\bJ}\psi(\cdot,t)\|_{L^2}\, \|\nabla_{\bP}R^+_{\textrm{c}}(t,\widehat{\bP})\psi(\cdot,t)\|_{L^2} \, .
\end{equation}
Using \eqref{eq:gradRbound},
\begin{equation*}
 \|\nabla_{\bP}R^+_{\textrm{c}}(t,\widehat{\bP})\psi(\cdot,t)\|_{L^2} \leq \cfrac{e^{\gamma_1(t)-3\gamma_3(t)}}{2m^3c^2} \||\widehat{\bP}|^3\psi(\cdot,t)\|_{L^2} \, .
\end{equation*}
Hence
\begin{equation}\label{eq:firsterr2}
 \left|\cfrac{m}{2}\sum_j\left\langle\{\widehat{J}_j,\partial_{P_j}R^+_{\textrm{c}}\}\right\rangle \right| \leq  \cfrac{e^{\gamma_1(t)-3\gamma_3(t)}}{2m^2c^2} \|\widehat{\bJ}\psi(\cdot,t)\|_{L^2} \||\widehat{\bP}|^3\psi(\cdot,t)\|_{L^2} \, .
\end{equation}
For the commutator with the potential, using the self-adjointness of $R^+_{\textrm{c}}(t)$ and $f(\widehat{\bx})$, we obtain
\begin{equation*}
 \left|\left\langle \cfrac{{\tt i}}{\hbar}[R^+_{\textrm{c}}(t),f(\widehat{\bx})]\right\rangle\right|
 \leq \cfrac{2}{\hbar}\left|\left\langle R^+_{\textrm{c}}(t)\psi,f(\widehat{\bx})\psi\right\rangle\right| \, .
\end{equation*}
By the bound on $R^+_{\textrm{c}}(t,\bP)$ and Plancherel's identity, we have
\begin{equation*}
 \left|\left\langle R^+_{\textrm{c}}(t)\psi,f(\widehat{\bx})\psi\right\rangle\right|
 \leq \cfrac{e^{\gamma_1(t)-3\gamma_3(t)}}{8m^3c^2}
 \||\widehat{\bP}|^3\psi\|_{L^2}\,\||\widehat{\bP}|(f(\widehat{\bx})\psi)\|_{L^2} \, .
\end{equation*}
This follows by distributing the factor $|\bP|^4$ in Fourier space between the two factors and applying the Cauchy--Schwarz inequality. Thus,
\begin{equation}\label{eq:commassumption}
 \left|\left\langle \cfrac{{\tt i}}{\hbar}[R^+_{\textrm{c}}(t),f(\widehat{\bx})]\right\rangle \right| \leq \cfrac{C_m}{c^2} e^{\gamma_1(t)-3\gamma_3(t)}\||\widehat{\bP}|^3\psi(\cdot,t)\|_{L^2}\,\||\widehat{\bP}|(f(\widehat{\bx})\psi(\cdot,t))\|_{L^2} \, ,
\end{equation}
where $C_m=1/(4m^3\hbar)$. The left-hand-side is finite for $\psi(\cdot,t)\in H^3(\R^n)$ and $f(\widehat{\bx})\psi(\cdot,t)\in H^1(\R^n)$. The commutator expectation can be understood in the quadratic-form sense under these assumptions.\\
Combining \eqref{eq:firsterr2} and \eqref{eq:commassumption}, one obtains
\begin{equation}\label{eq:Ebound}
  \left.
  \begin{array}{lcl}
  |\mathcal{E}_c(t)| & \leq & \cfrac{e^{\gamma_1(t)-3\gamma_3(t)}}{c^2} \Big[ \cfrac{1}{2m^2}\|\widehat{\bJ}\psi(\cdot,t)\|_{L^2} \, \||\widehat{\bP}|^3\psi(\cdot,t)\|_{L^2}\\
    & & \hspace{20mm}+e^{\gamma_2(t)}C_m\||\widehat{\bP}|^3\psi(\cdot,t)\|_{L^2}\,\||\widehat{\bP}|(f(\widehat{\bx})\psi(\cdot,t))\|_{L^2}  \Big] \, .
\end{array}
\right.
\end{equation}
Therefore, if
\begin{equation}\label{eq:integrablecondition}
    \left.
  \begin{array}{ll}
    \int_0^\infty e^{\gamma_1(s)-3\gamma_3(s)} \Big[ \|\widehat{\bJ}(s)\psi(\cdot,s)\|_{L^2}\,\||\widehat{\bP}|^3\psi(\cdot,s)\|_{L^2} & \\
       \hspace{30mm}+e^{\gamma_2(s)}\||\widehat{\bP}|^3\psi(\cdot,s)\|_{L^2}\,\||\widehat{\bP}|(f(\widehat{\bx})\psi(\cdot,s))\|_{L^2}  \Big]ds<\infty \, , &
\end{array}
\right.
  \end{equation}
then, provided the integral is bounded uniformly in $c$, $\sup_{t\geq 0}A_c(t)=O(c^{-2})$, so that from \eqref{eq:rate0}, we get
\begin{equation}\label{eq:ratec}
 \langle f(\widehat{\bx})\rangle-f(\boldsymbol{0}) \leq \left(W_{\textrm{NR}}(0)+\cfrac{C}{c^2}\right)e^{-\gamma_2(t)} \, .
\end{equation}
This concludes the proof. $\Box$

\medskip

\subsection{Convergence of positive-energy Dirac optimization in the nonrelativistic regime}
The scalar Hamiltonian \eqref{eq:Hplus} is the leading positive-energy band Hamiltonian. For the original Dirac equation, let $U_t$ denote a time-dependent diagonalizing/Foldy-Wouthuysen transform, and let $P_+$ be the positive-energy block projection. Suppose that the positive component
\begin{equation*}
 \psi_+=P_+U_t\Psi \, ,
\end{equation*}
satisfies
\begin{equation}\label{eq:effeq}
{\tt i}\hbar\partial_t\psi_+ =\bigl(H_{\textrm{B}}^++B_c\bigr)\psi_++R^+_c(t),
\end{equation}
where $B_c$ is the band-reduction correction and $R^+_c$ represents leakage/nonadiabatic coupling to the negative-energy band. We can state the following theorem:
\begin{theo}[Positive-energy Dirac optimization rate]
Let $f\in C^1(\R^n)$ be convex with unique minimizer $\bx^*=\boldsymbol{0}$ and $f(\boldsymbol{0})=0$, and assume the scaling conditions
\begin{eqnarray*}
 \dot\gamma_3(t)=e^{\gamma_1(t)}, \,\, \dot\gamma_2(t)\leq e^{\gamma_1(t)} \, .
\end{eqnarray*}
Suppose that $\psi_+$ solves the positive-energy effective equation \eqref{eq:effeq} and that the expectations entering the Lyapunov identity are finite. Then, defining $\langle f(\widehat{\bx})\rangle_+:=\langle\psi_+,f(\widehat{\bx})\psi_+\rangle$ and $W_+(t):=\langle\psi_+(t),\mathcal W_t\psi_+(t)\rangle$ where
\begin{equation}
 \mathcal{W}_t=\cfrac{m}{2}\widehat{\bJ}^2+e^{\gamma_2(t)}f(\widehat{\bx}) \, ,
\end{equation}
there exists a positive constant $C$ such that 
\begin{eqnarray*}
 \langle f(\widehat{\bx})\rangle_+ - f(\widehat{\bx}^*)  \leq \Big(W_+(0)+\cfrac{C}{c^2}\Big)e^{-\gamma_2(t)}.
\end{eqnarray*}
\end{theo}

\noindent{\bf Proof.} Assuming again that $f(\bx^*)=0$, and repeating the previous calculation adds the error
\begin{equation*}
 \mathcal E_{\rm band}(t) =\left\langle \cfrac{{\tt i}}{\hbar}[B_c(t),\mathcal{W}_t]\right\rangle +\cfrac{2}{\hbar}\operatorname{Im}\left\langle \mathcal W_t\psi_+(t),r^+_c(t)\right\rangle \, .
\end{equation*}
Hence the full effective estimate becomes
\begin{equation*}
 \langle f(\widehat{\bx})\rangle_+ \leq e^{-\gamma_2(t)} \left[ W_+(0)+ \int_0^t \bigl(\mathcal{E}_c(s)+\mathcal{E}_{\rm band}(s)\bigr)_+ ds \right] \, .
\end{equation*}
Consequently, if
\begin{equation*}
 \sup_{t\geq 0} \int_0^t \bigl(\mathcal E_c(s)+\mathcal E_{\rm band}(s)\bigr)_+\,ds<\infty \, ,
\end{equation*}
then the positive-energy component obeys
\begin{equation*}
 \langle f(\widehat{\bx})\rangle_+=O(e^{-\gamma_2(t)}) \, .
\end{equation*}
Theorem \ref{thm:main} allows to conclude. $\Box$

%% file: num12.tex
\section{Numerical experiments}\label{sec:num}
We present illustrative experiments for the Dirac-based optimization framework. Subsection~\ref{subsec:class} considers Bregman-scaled dynamics using classical solvers, while Subsection~\ref{subsec:quantum} presents a hardware experiment and a quantum-circuit simulation. The codes are accessible at \url{https://github.com/jason-dever/quantum-dirac-solver/tree/main}.

An exploratory comparison using nonlinear Kostin-type damping is presented separately in \ref{append:kostin_experiment}. That auxiliary model differs from the unitary Bregman-scaled evolution and is not used to validate the proposed quantum algorithm.

\subsection{Illustrative classical experiments}\label{subsec:class}
The following experiments examine the spatial density and candidate positions generated by the Bregman-scaled Dirac dynamics, followed by classical local refinement.

\subsubsection{Relativistic-Bregman dynamics}
\begin{figure}[htbp]
  \centering
\includegraphics[width=0.9\textwidth]{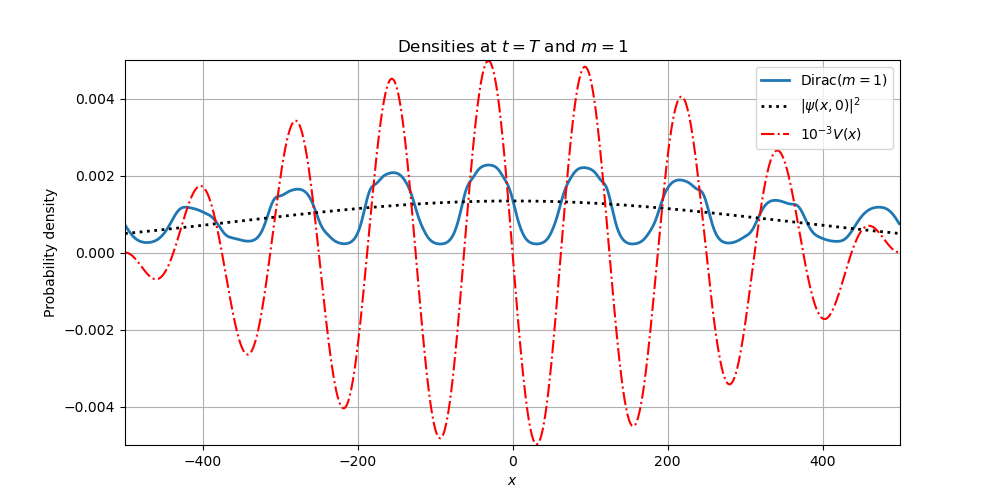}\\
\includegraphics[width=0.9\textwidth]{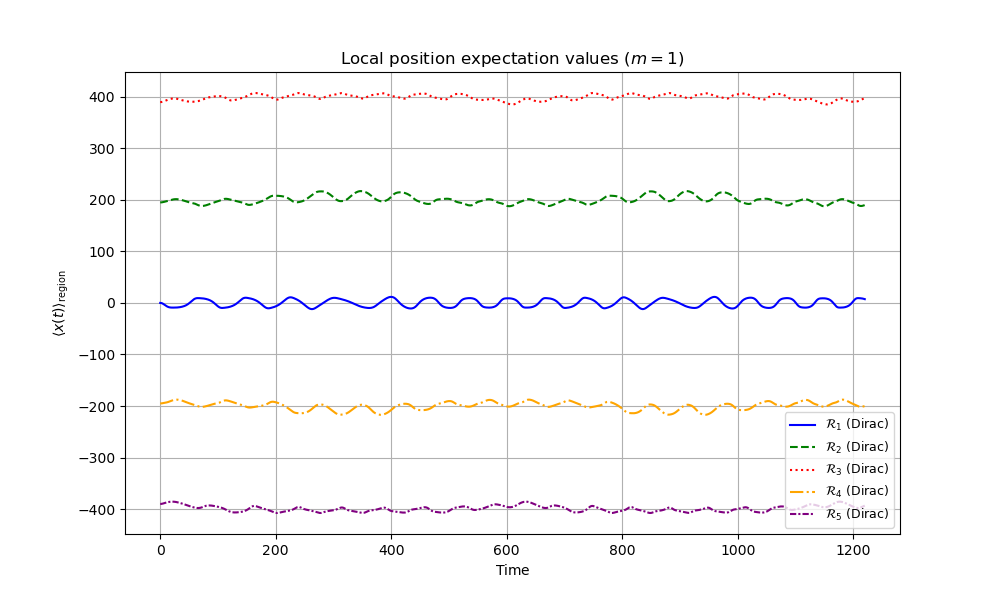}
\caption{{\bf Experiment 1.} (Top) Density $\rho(x,T)$ for Dirac at final time $t=T$. Initial density shown with dotted lines as well as the potential $f$ ($10^{-3}f(x)$ to fit on the same graph as the particle densities). (Bottom) Regional position expectation values.}
\label{fig1B}
\end{figure}

In this subsection, we now consider the Dirac equation which was derived in Section \ref{sec:RQND}.
\noindent{\bf Experiment 1.}
In the following experiment,  the potential (functional) is defined as follows:
    \begin{eqnarray*}
    f(x) = -5 \Big(1 - \Big(\cfrac{x}{x_\text{max}}\Big)^2\Big) \sin\Big(8\pi\cfrac{x}{x_\text{max}} \Big) \, .
    \end{eqnarray*}
The considered 1-D Dirac equation with a potential $f$, and mass $m$ reads:
\begin{eqnarray}\label{full-1D}
{\tt i} \cfrac{\partial \psi}{\partial t} = - {\tt i}e^{\gamma_1(t)} \sigma_x \cfrac{\partial \psi}{\partial x} + mc^2e^{\gamma_1(t)+\gamma_3(t)} \sigma_z \psi + e^{\gamma_1(t)+\gamma_2(t)+\gamma_3(t)}f(x)\psi  \, ,
\end{eqnarray}
where the $\gamma_i$'s are chosen as follows:
\begin{eqnarray*}
\gamma_1(t) =-\cfrac{\log(2)-\log(t)}{2} ,\,\,\, \gamma_2(t)=\cfrac{\log(2)-\log(t)}{10}, \,\,\, \gamma_3(t)=-\cfrac{t}{2} \, .
  \end{eqnarray*}
The Dirac equation is solved using the numerical scheme developed in \cite{cpc2012} and presented in Section \ref{sec:num_meth}. Notice that since $\gamma_{1}$ is not zero, we have to take the spectral method, the lattice Boltzmann method does not work because the translation different at every time step. Initially, the large component is the following normalized (by $\mathcal{N}_0$) Gaussian wavepacket covering the full domain
    \begin{eqnarray*}
    \psi_{1}(x,0) = \exp\Big(-\cfrac{(x-x_0)^2}{2\sigma^2}\Big)/\mathcal{N}_0,\qquad x_0=0,\quad \sigma=500 \, .
    \end{eqnarray*}
    The small component is taken null $\psi_{2} = 0$. In order to compute the local mean positions, we use the five spatial regions defined in \ref{append:kostin_experiment}, Eq.~\eqref{Region1}, and in $\mathcal{R}_{\ell}$ ($\ell=1,\cdots,5$), the mean positions are again given by \eqref{Region2}.  The numerical data is as follows: the computational domain is $[-500,500]$, the number of gridpoints is $N_x = 1024$ and the time-step is chosen as $\Delta t = \Delta x/c$ (CFL=1). The number of time iterations is $1250$ and the final time is $T=1250\Delta t$.
In the experiments we also take $c=1$ and $m=1$.  In Fig. \ref{fig1B} (Top), we report the relative density at time $T$, for a Dirac particle, showing in both cases the concentration of the particle density in the vicinity of the local minima and maxima. 

In Fig. \ref{fig1B} (Bottom), we report the local expectation values (in the 5 subdomains) for the Dirac equation,  as function of time. We observe that the expectation values are not directly converging towards to the local minima, the equation simultaneously capture the local minima and maxima.

\begin{figure}[htbp]
  \centering
  \includegraphics[width=1.0\textwidth]{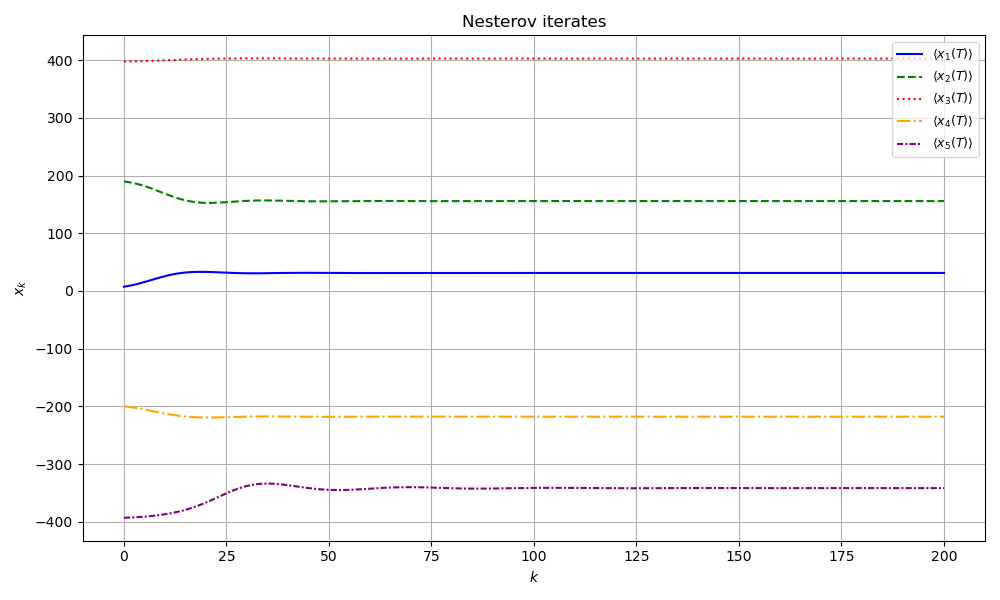}\\
    \includegraphics[width=1.0\textwidth]{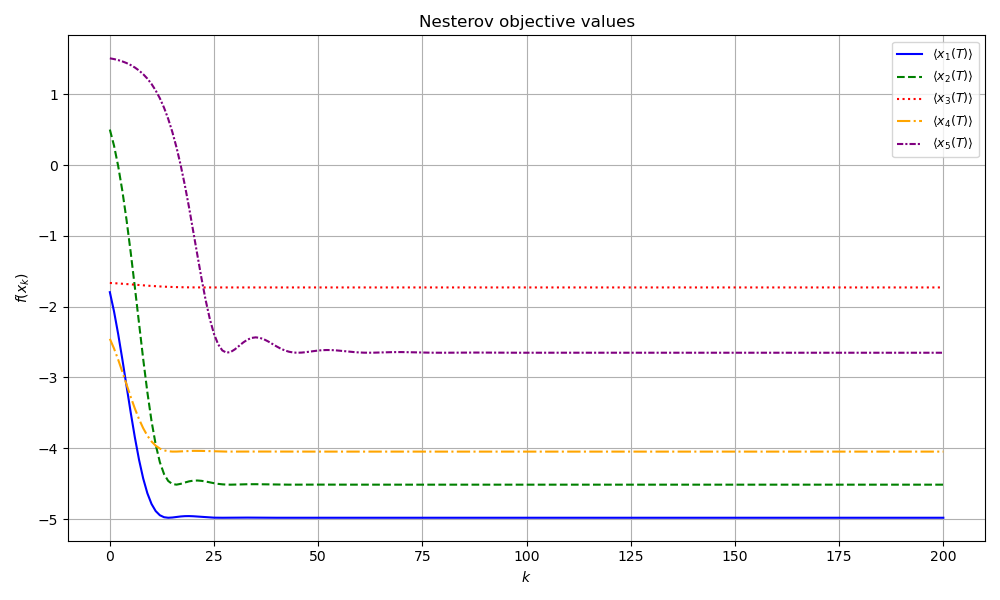}
\caption{{\bf Experiment 1.}  Nesterov convergence where $x_0=\langle x(T)\rangle_{\ell}$ with $\ell=1,\cdots,5$. (Top) Graph $\{(k,x_k) \,\, : \,\, k\geq 0\}$. (Bottom) $\{(k,f(x_k)) \,\, : \,\, k\geq 0\}$.}
\label{fig4B}
\end{figure}

For the sake of completeness, we show the convergence graph of a classical Nesterov algorithm (with learning rate $5$) starting from $\langle x(T)\rangle_{\ell}$ with $\ell=1,\cdots,5$ and where $m=1$ and $T=25000\Delta t$ in the Dirac solver. More specifically, in Fig. \ref{fig4B} (Top), we report $\{(k,x_k) \,\, : \,\, k\geq 0\}$ with $x_0=\langle x(T)\rangle_{\ell}$ with $\ell=1,\cdots,5$ and in Fig. \ref{fig4B} (Bottom), we report $\{(k,f(x_k)) \,\, : \,\, k\geq 0\}$ showing the effect of the preliminary Dirac computation.\\

\begin{figure}[htbp]
      \centering
      \includegraphics[width=0.9\textwidth,height=0.3\textheight,keepaspectratio]{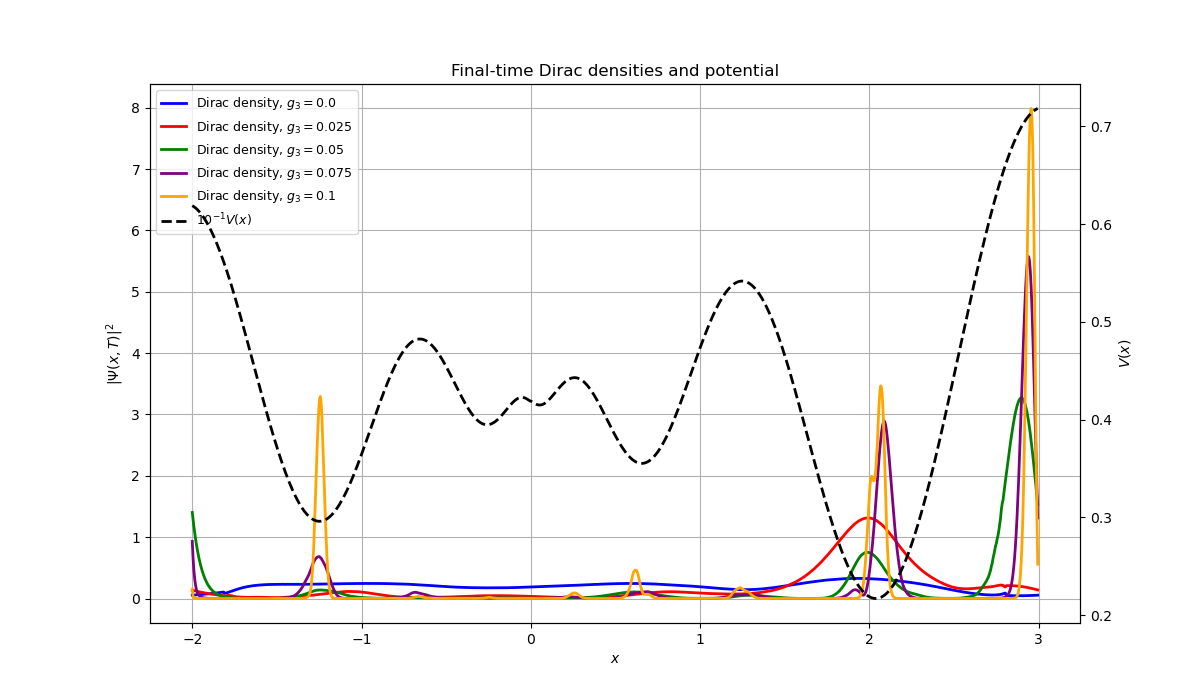}\\  
  \includegraphics[width=0.9\textwidth,height=0.3\textheight,keepaspectratio]{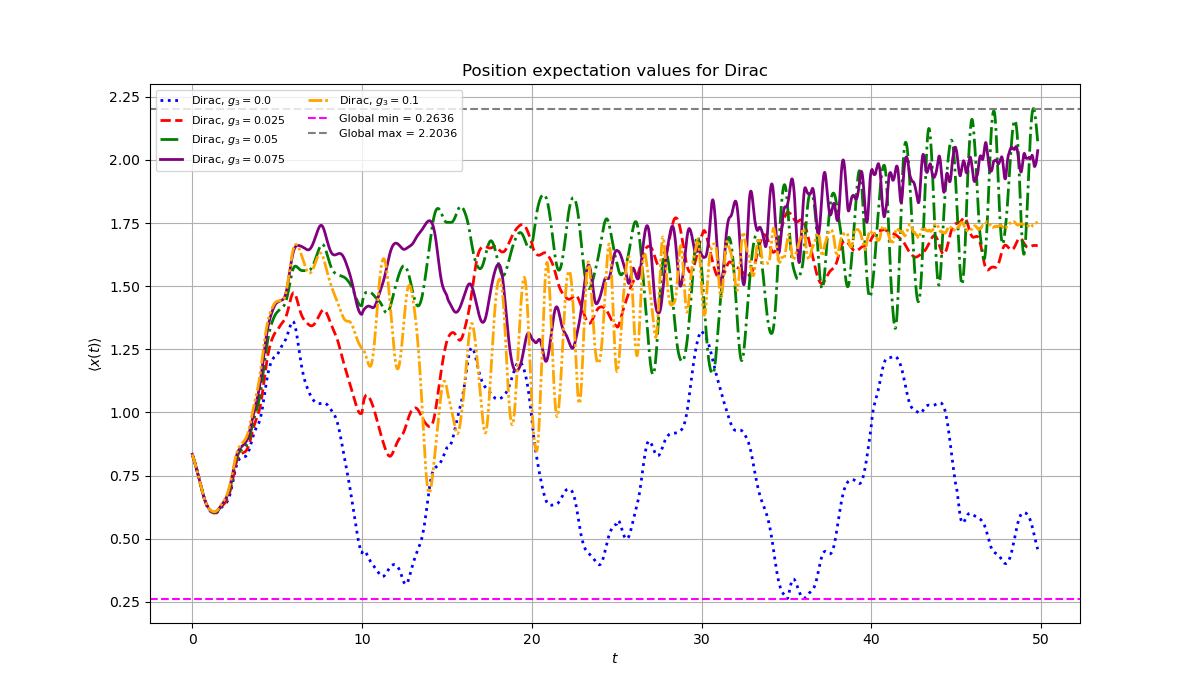}\\
    \includegraphics[width=0.9\textwidth,height=0.4\textheight,keepaspectratio]{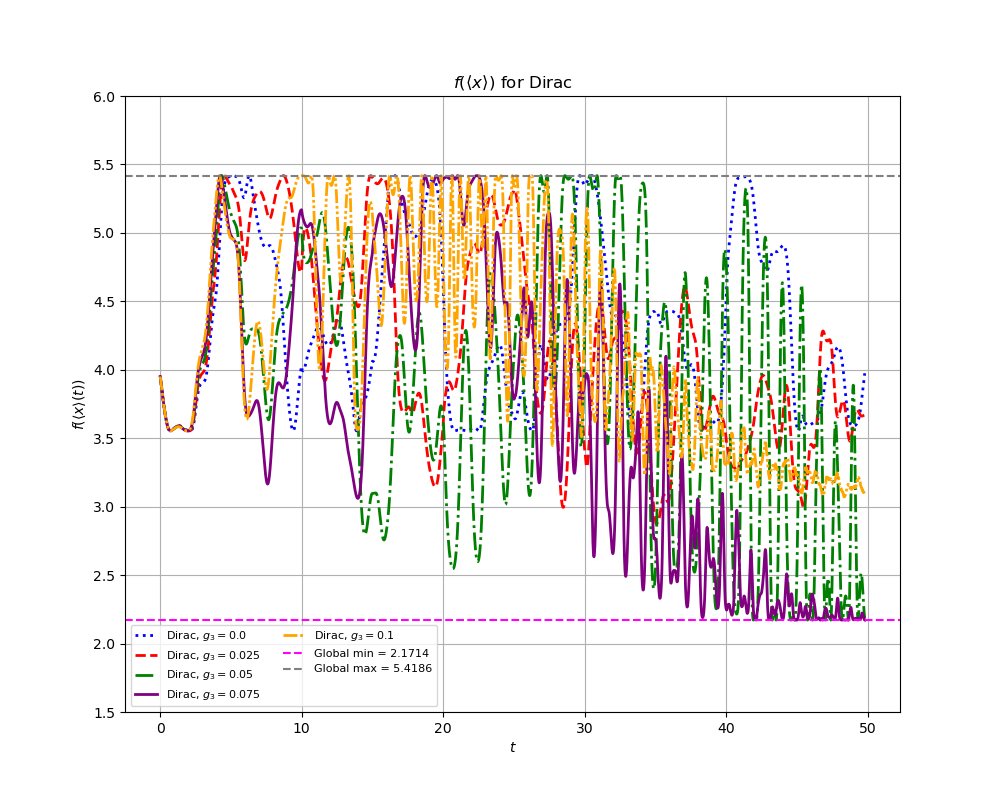}
\caption{{\bf Experiment 2.} (Top)  (Middle) Position expectation values as function of time: $t\mapsto \langle x(t)\rangle$. (Bottom) Potential value at position expectation values as function of time: $t\mapsto f(\langle x(t)\rangle)$.}
\label{fig6}
    \end{figure}

\noindent{\bf Experiment 2.} In the following experiment,  we consider a Schwefel's potential
\begin{equation}\label{pot_f}
f(x) = 4.189829 - x\sin(\sqrt{|100x|}),
\quad x \in [-5,5] \, ,
\end{equation}
and an initial data localized in the zone covering ``small'' local minima.
    \begin{eqnarray*}
    \psi_{1}(x,0) = \exp\Big(-\cfrac{(x-x_0)^2}{2\sigma^2}\Big)/\mathcal{N}_0 \, ,
    \end{eqnarray*}
    where $x_0=1$, and $\sigma=2$. In \eqref{full-1D} with
\begin{eqnarray}\label{g3}
\gamma_1(t) = 0  ,\,\,\, \gamma_2(t)=\cfrac{\log(2)-\log(t)}{10}, \,\,\, \gamma_3(t)=g_3 t \, ,
  \end{eqnarray}
where $g_3$ is a real parameter.    The number of gridpoints is $1024$. We use $c=1$, $m=1$, $\Delta t=\Delta x/c$, and a final time $T=10000\Delta t$.  Using the same data as above, we compare the mean positions as a function of time, that is $t\mapsto \langle x(t)\rangle$ for different values of $g_3$ in \eqref{g3}, namely $g_3=0$, $g_3=0.025$, $g_3=0.05$, $g_3=0.075$, $g_3=0.1$.  The expectation values are reported in Fig. \ref{fig6} (Middle), and the corresponding values of the potential $t\mapsto f\big(\langle x(t)\rangle\big)$ are represented in Fig. \ref{fig6} (Bottom). This experiment shows that, as expected, the choice of the functions $\gamma_i$ may be crucial to improve the convergence towards local extrema.
    
\subsection{Quantum experiments.}\label{subsec:quantum}
    In this section, we propose an implementation of the quantum algorithm derived in Section \ref{sec:Dirac} for minimizing a quadratic potential based on the QFT (rather than QLB). This objective here is to show the feasibility of the approach on simple tests. The code is based on the library {\tt Qiskit}, see \cite{Qiskit1,Qiskit2}. In the following experiment, for the sake of simplicity we consider the case $\gamma_i\equiv 0$, which corresponds to the standard Dirac equation.\\
    \\
    \noindent{\bf Experiment 3.}  The first experiment is run on {\tt IBM-Quantum} computer \cite{IBMQuantum}. In this simple experiment, we show that implementing the QFT-based quantum algorithm from Section \ref{sec:Dirac} for solving the Dirac equation (in 1-D), with a quadratic potential: $f(x)=x^2$ (without damping), allows for an exponential speed-up compared to a classical algorithm. We report in logscale, the QPU-time (in microseconds) for $4096$ shots of the solver, provided by IBM for 1 time step, as a function of the number of gridpoints : $N_x=2^{n_x}$, where $n_x$ represents a number of qubits varying from $n_x=2$ ($N_x=4$) to $n_x=22$ ($N_x=4194304$). The classical solver scales in $\mathcal{O}(N_x\log N_x)$, while the quantum algorithm is supposed to scale in $\mathcal{O}(\log(N_x))$, which is consistent with the obtained results. Actually the scaling of the {\tt IBM Quantum} seems even better than $\log(N_x)$. \\
    \\
        \begin{figure}[htbp]
      \centering
      \includegraphics[width=0.8\textwidth]{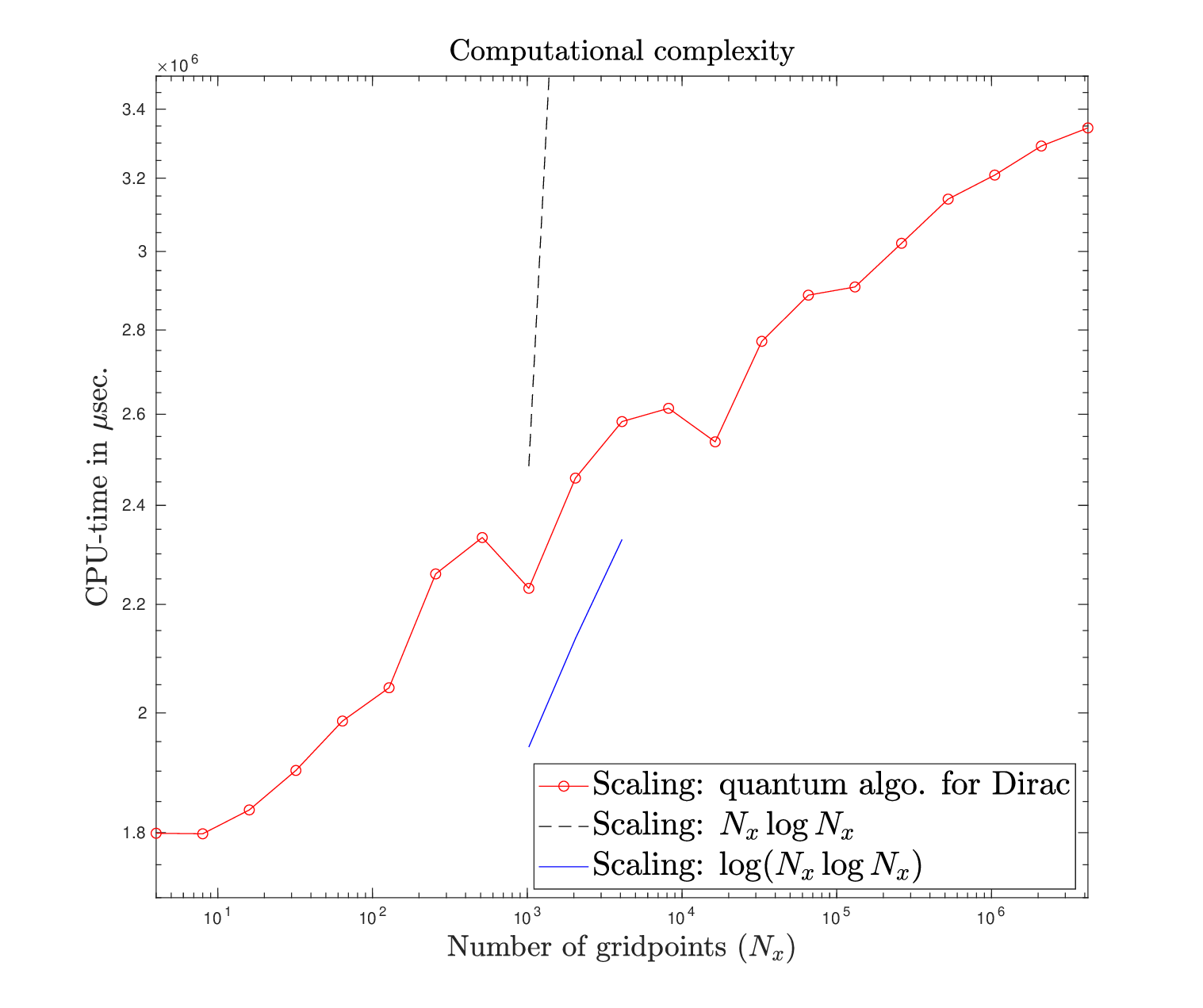} 
\caption{{\bf Experiment 3.} Scaling of the quantum algorithm: $(t_{n_x},N_x)$ for $N_x=2^{n_x}$ with $n_x=1,\cdots,22$.}
\label{fig5}
    \end{figure}
In Fig. \ref{fig5bis}, we also represent the circuit for 1 time step of the Dirac equation quantum algorithm.\\
\begin{figure}[htbp]
  \centering
    \includegraphics[width=1.0\textwidth]{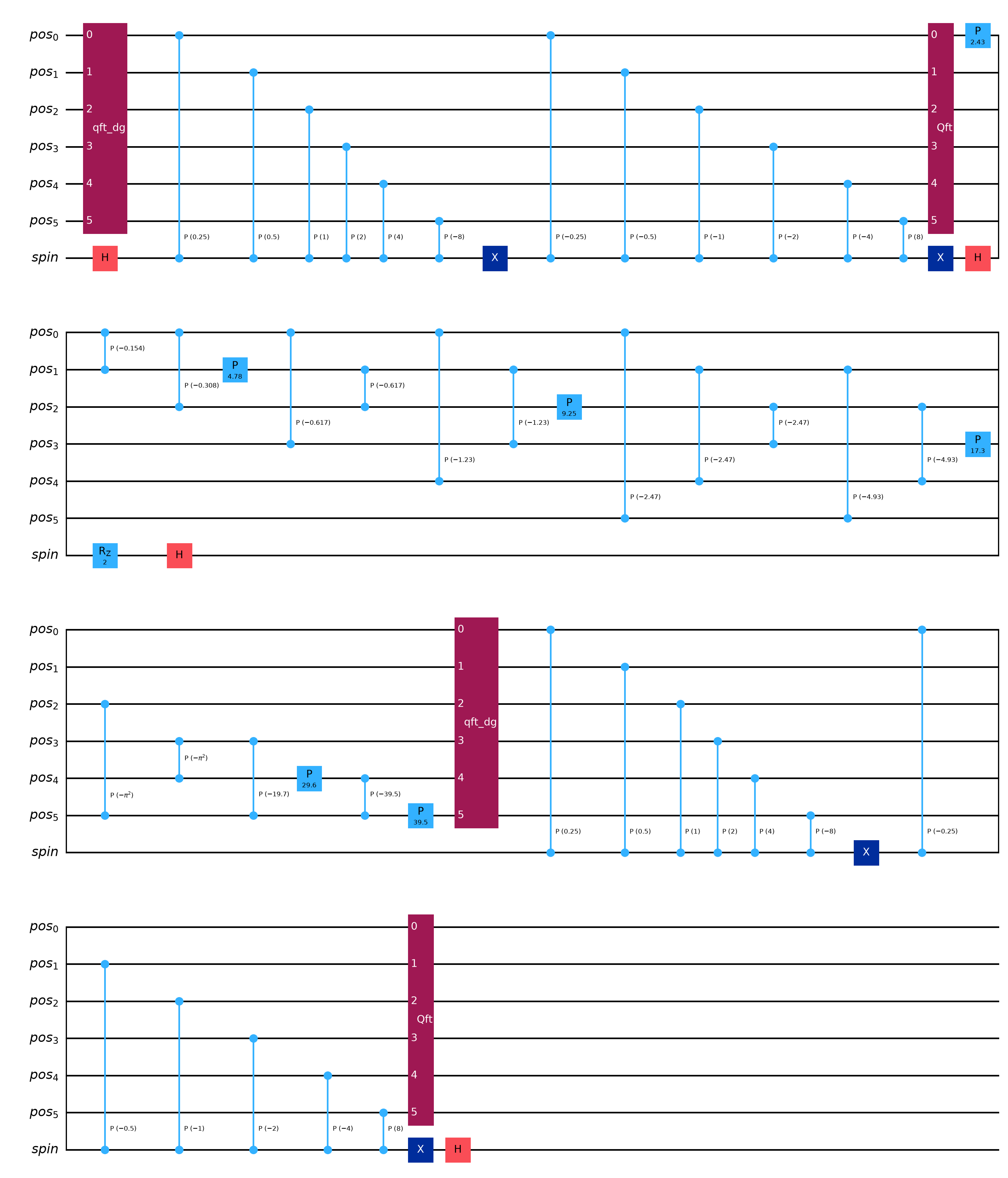}
\caption{{\bf Experiment 3.} Quantum circuit of the Dirac equation solver.}
\label{fig5bis}
\end{figure}
\noindent{\bf Experiment 4.} This experiment implements a quantum-circuit for the approximation of a two-dimensional Dirac equation with a scalar external potential, with periodic boundary condition on the domain $\Omega=[-\pi,\pi)\times [-\pi,\pi)$ as we implement a QFT-based algorithm for solving the Dirac equation. In the experiments we have selected $m=1$. The spatial domain is represented by two quantum registers. The numbers of qubits used in the $x$-, and $y$-directions are respectively $n_x=5$, $n_y=5$, and consequently, the numbers of grid points are $N_x=2^{n_x}=32$, $N_y=2^{n_y}=32$, and the total number of spatial grid points is $N_{\mathrm{grid}} = N_xN_y = 1024$. The time-step chosen in the simulations is fixed to $\Delta t=0.05$. The complete system register contains the ten spatial qubits and two spin qubits. Hence, the total number of qubits is $12$ and the one-step quantum circuit depth is $50$ and the circuit size is $59$. The initial spatial profile is a centered Gaussian $g(x,y) = \exp\big(-3(x^2+y^2)/4 \big)/\mathcal{N}_0$, where $\mathcal{N}_0$ is the discrete Euclidean normalization factor. Only the first spinor component is initially populated:
\begin{equation*}
  \psi(x,y,0) = \big(g(x,y),0,0,0\big)^T \, .
\end{equation*}
The functional $f$ to minimize corresponds to a potential in the Dirac equation. It is defined as 
\begin{equation*}
    f(x,y) = -10 \exp\Big(-2\big((x-x_c)^2+(y-y_c)^2 \big) \Big),
\end{equation*}
with $x_c=4\Delta x$, $y_c=5\Delta x$. We implement the algorithm defined in Section \ref{sec:Dirac} using a second order symmetric splitting for better accuracy. In the following, the code was run on a classical computer, using the library {\tt Qiskit} emulating a quantum computer,  see \cite{Qiskit1,Qiskit2}. In Fig. \ref{fig8} (Left), we report the density $\rho(x,y,T)=\sum_{i=1}^4|\psi_i(x,y,T)|^2$, without potential at time $T=2$, corresponding to $40$ time-iterations exhibiting a ring solution. Then we represent in Fig. \ref{fig8} (Right) the solution at $T=9$ ($90$ time iterations) illustrating the attraction effect of the potential.
\begin{figure}[htbp]
  \centering
  \includegraphics[width=0.45\textwidth]{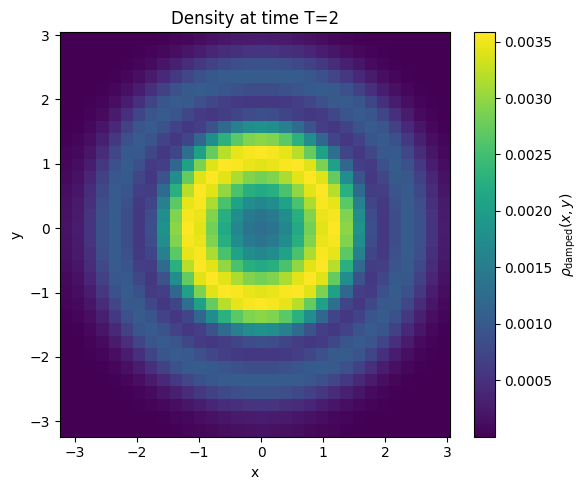}
  \includegraphics[width=0.45\textwidth]{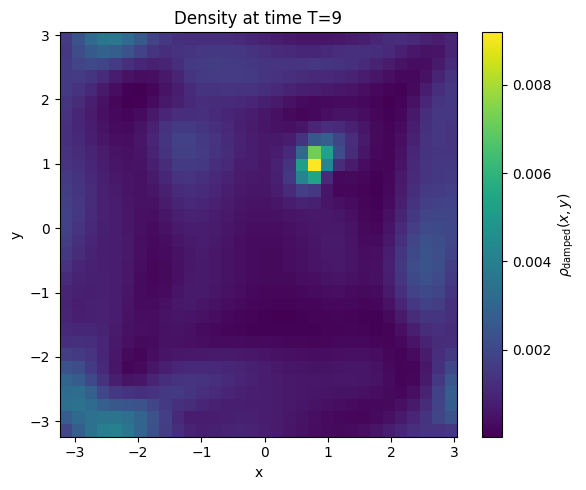}
    \caption{{\bf Experiment 4.} (Left) Density at $T=2$ with no potential. (Right) Density at $T=9$ with potential.}
\label{fig8}
\end{figure}
We then report in Fig. \ref{fig7}, the position operator in the first quadrant of the domain $Q_1=\{(x,y) \in \R^2_+\}$,  in presence of the potential for $t\in [0,9]$
\begin{eqnarray*}
\langle x \rangle_{Q_1}(t) = \cfrac{\int_{Q_1}x\rho(x,y,t)dxdy}{\int_{Q_1}\rho(x,y,t)dxdy}\, \,\,\, \langle y \rangle_{Q_1}(t) = \cfrac{\int_{Q_1}y\rho(x,y,t)dxdy}{\int_{Q_1}\rho(x,y,t)dxdy} \, .
\end{eqnarray*}
We observe that, as expected, the mean positions are very close to $\bx_c=(x_c,y_c)=(4\Delta x,5\Delta y)$, corresponding to the global minimum. Naturally, due to the low number of qubits (then of gridpoints) used in the simulations, the solution of the Dirac equation is not very accurate. Nevertheless, the approximation of the global minimal remains very good, allowing for a very fast convergence of the refinement step, using a classical optimization algorithm starting from $\langle \bx(T) \rangle$. For completeness, we report the graph of convergence Nesterov algorithm (taking learning rate $0.05$), starting from  $\langle \bx(T) \rangle$ vs starting (arbitrarily) from $(0,0)$. Specifically, we report $\|\bx_k-\bx_c\|$ as a function of iteration $k$, with $\bx_0 = (0,0)$,  and with $\bx_0=\langle \bx(T) \rangle \approx (0.81,1.05)$, showing the effect of the preliminary quantum computing of the mean particle position.
\begin{figure}[htbp]
  \centering
  \includegraphics[width=0.45\textwidth]{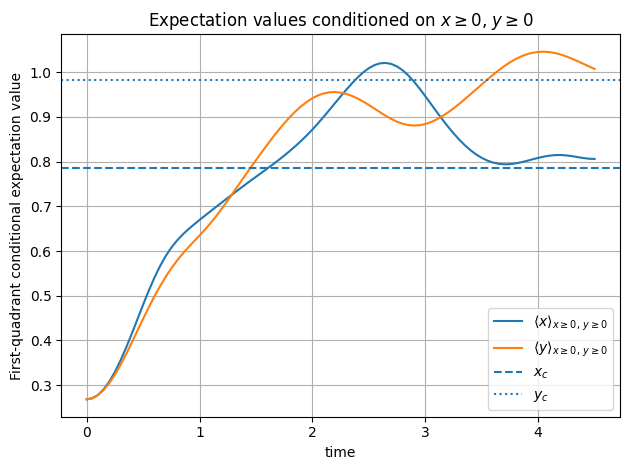}
    \includegraphics[width=0.45\textwidth]{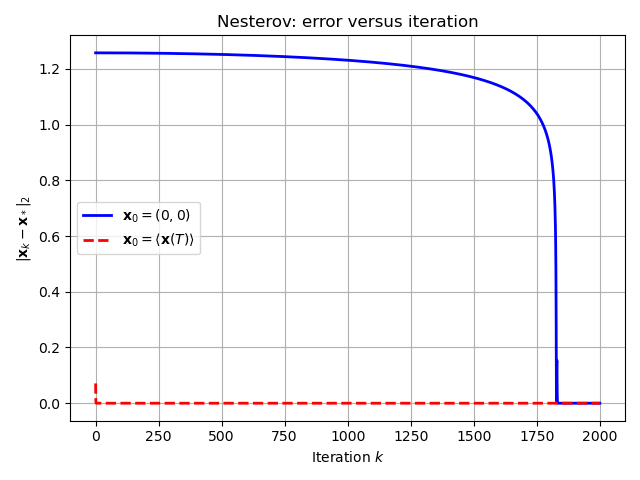}
\caption{{\bf Experiment 4.} (Left) Mean positions as function of time in first quadrant: $(t,\langle x \rangle_{x\geq 0,y\geq 0}(t))$ and $(t,\langle y \rangle_{x\geq 0,y\geq 0}(t))$. (Right) Nesterov algorithm starting from $\bx_0=(0,0)$ and $\bx_0=\langle \bx(T) \rangle$.}
\label{fig7}
\end{figure}

%% file: App-proof12.tex
\appendix

\section{Proof of Proposition~\ref{prop:scaled_branch_limit}}\label{append:scaled_branch_limit}

We start directly from the exact branch equations \eqref{eq:scaled_energy_branch_evolution}, using the symmetric energy-branch decomposition of \cite{mauser} and estimating the time-dependent projectors. All variables remain dimensional. Set $I=[t_0,T]$ and keep $m>0$, $\hbar>0$, the scaling functions, and the potential fixed as $c\to\infty$. Constants below may depend on these fixed quantities, the interval, and the uniform initial $H^4$-bound, but are independent of $c\geq c_*>0$, where $c_*$ is fixed. In particular, for $f \in W^{4,\infty}(\R^n;\R)$, and $\Psi_I^c\in H^{4}(\R^n;\C^N)$ the solution to the time-dependent Dirac equation to \eqref{eq:intro_quantum_bregman} is in $C^{1}(I;H^4(\R^n;\C^N))$.  Hereafter, all spatial norms are taken on $\R^n$. In the following, we use $D_c$, $E_c$, $\Lambda_\pm$, $\theta_c$, and $\phi_\pm^c$ as defined in \eqref{eq:scaled_kinetic_projectors} and \eqref{eq:scaled_branch_phases}. We also recall that $V(t,\bx)=e^{\gamma_1(t)+\gamma_2(t)+\gamma_3(t)}f(\bx)\I_N$. Then, suppressing the operator arguments $(t,\widehat{\bP})$. Define
\begin{equation*}
K_c(t)=E_c(t,\widehat{\bP})-mc^2e^{\gamma_1(t)+\gamma_3(t)}\I_N.
\end{equation*}
Equation~\eqref{eq:scaled_energy_branch_evolution} then reads
\begin{equation*}
\begin{aligned}
{\tt i}\hbar\partial_t\phi_\pm^c
&=(\pm K_c+V)\phi_\pm^c+R_\pm^c,\\
R_\pm^c
&=\left([\Lambda_\pm,V]+{\tt i}\hbar\partial_t\Lambda_\pm\right)
\left(\phi_\pm^c+e^{\pm2{\tt i}\theta_c}\phi_\mp^c\right).
\end{aligned}
\end{equation*}
Scalar Fourier multipliers such as $E_c$ act componentwise on spinors.

The self-adjoint kinetic operator $D_c(t,\widehat{\bP})$ commutes with spatial derivatives. Thus the $H^1$ energy estimate for \eqref{damped_dirac} involves only commutators with $V$. Since $f\in W^{1,\infty}$ and the initial data are uniformly bounded in $H^1$, an energy method combined with Gr\"onwall's inequality leads to
\begin{equation}\label{eq:branch_uniform_regularity}
\sup_{t\in I}\|\Psi^c(t)\|_{H^4}\leq C.
\end{equation}
The same bound holds for $\phi_\pm^c$, since the phases have modulus one and the orthogonal Fourier projectors have norm at most one on every $H^s$.

To estimate the projectors, write their symbols as
\begin{equation*}
\Lambda_\pm(t,\bP)
=\cfrac{1}{2}\left(\I_N\pm\cfrac{\beta+\boldsymbol{\alpha}\cdot\boldsymbol r}{\sqrt{1+|\boldsymbol r|^2}}\right),
\qquad \boldsymbol r=\cfrac{e^{-\gamma_3(t)}\bP}{mc}.
\end{equation*}
We recall that the mass-matrix projectors are defined by $\Pi_\pm=(\I_N\pm\beta)/2$. We then have
\begin{equation*}
\Lambda_\pm(t,\bP)-\Pi_\pm = \cfrac{\beta}{2}\left(\cfrac{1}{\sqrt{1+|\br|^2}}-1\right) \pm \cfrac{1}{2}\cfrac{\boldsymbol{\alpha}\cdot\boldsymbol r}{\sqrt{1+|\boldsymbol r|^2}}
\end{equation*}
Then from $\partial_t\boldsymbol r=-\dot\gamma_3\boldsymbol r$ there exist a positive constant $C$ such that in matrix-norm

\begin{equation*}
\|\Lambda_\pm(t,\bP)-\Pi_\pm\|\leq\frac{C}{c}|\bP|,
\qquad
\|\partial_t\Lambda_\pm(t,\bP)\|\leq\frac{C}{c}|\bP|.
\end{equation*}
Hence, by Plancherel's identity, for $u\in H^1$,
\begin{equation*}
\|(\Lambda_\pm-\Pi_\pm)u\|_{L^2}
+\|(\partial_t\Lambda_\pm)u\|_{L^2}
\leq\cfrac{C}{c}\|u\|_{H^1} \, .
\end{equation*}
Here the fixed factor $\hbar$ from $\widehat{\bP}=-{\tt i}\hbar\nabla$ is absorbed into $C$. Since $V$ is proportional to the spinor identity, $[\Pi_\pm,V]=0$. Hence
\begin{equation*}
[\Lambda_\pm,V]u
=(\Lambda_\pm-\Pi_\pm)(Vu)-V(\Lambda_\pm-\Pi_\pm)u.
\end{equation*}
As $f \in W^{1,\infty}$ and $\gamma_i$'s are $C^1(I,\R)$, in particular we have $V \in C^0(I;L^{\infty})$, so that
\begin{equation*}
\|[\Lambda_\pm,V]u\|_{L^2}\leq\cfrac{C}{c}\|u\|_{H^1} \, .
\end{equation*}
Together with \eqref{eq:branch_uniform_regularity}, these estimates imply
\begin{equation}\label{eq:branch_remainder_bound}
\sup_{t\in I}\|R_\pm^c(t)\|_{L^2}\leq\cfrac{C}{c}.
\end{equation}
This includes the time derivative of the projectors and requires no cancellation of the oscillatory phases.

\medskip 

Next, define the limiting kinetic operator
\begin{equation*}
K_0(t)=\cfrac{e^{\gamma_1(t)-\gamma_3(t)}}{2m}|\widehat{\bP}|^2
=-\cfrac{\hbar^2}{2m}e^{\gamma_1(t)-\gamma_3(t)}\Delta,
\end{equation*}
acting componentwise. For $z\geq0$, the global bound $|\sqrt{1+z}-1-z/2|\leq z^2/8$, applied with $z=e^{-2\gamma_3(t)}|\bP|^2/(m^2c^2)$, gives
\begin{equation*}
\left|E_c(t,\bP)-mc^2e^{\gamma_1(t)+\gamma_3(t)}
-\cfrac{e^{\gamma_1(t)-\gamma_3(t)}}{2m}|\bP|^2\right|
\leq\cfrac{e^{\gamma_1(t)-3\gamma_3(t)}}{8m^3c^2}|\bP|^4.
\end{equation*}
Thus, without any momentum cutoff, and for $u \in H^4$
\begin{equation*}
\|(K_c-K_0)u\|_{L^2}\leq\cfrac{C}{c^2}\|u\|_{H^4}.
\end{equation*}
Consequently,
\begin{equation*}
{\tt i}\hbar\partial_t\phi_\pm^c
=(\pm K_0+V)\phi_\pm^c+\rho_\pm^c,
\qquad
\rho_\pm^c=\pm(K_c-K_0)\phi_\pm^c+R_\pm^c,
\end{equation*}
with in particular $\sup_{t\in I}\|\rho_\pm^c(t)\|_{L^2}\leq C/c$. \\

\medskip 

Let now consider $\phi_\pm^0$ solution to ${\tt i}\hbar\partial_t\phi_\pm^0=(\pm K_0+V)\phi_\pm^0$, with initial data $\phi_{\pm,I}^0 \in H^4(\R^n;\C^{N})$. These are exactly \eqref{eq:scaled_schrodinger_limit} and \eqref{eq:negative_scaled_schrodinger_limit}. The real potential and smooth real kinetic coefficient define unitary Schr\"odinger propagators. Duhamel's formula gives
\begin{equation*}
\begin{aligned}
\|\phi_\pm^c(t)-\phi_\pm^0(t)\|_{L^2}
&\leq\|\phi_\pm^c(t_0)-\phi_{\pm,I}^0\|_{L^2}
+\cfrac{1}{\hbar}\int_{t_0}^t\|\rho_\pm^c(s)\|_{L^2}\,ds.
\end{aligned}
\end{equation*}
Since $\theta_c(t_0)=0$ and $\hbar$ is fixed, then from \eqref{eq:scaled_branch_phases} we obtain
\begin{equation*}
\sup_{t\in I}\|\phi_\pm^c(t)-\phi_\pm^0(t)\|_{L^2}
\leq\|\Lambda_\pm(t_0,\widehat{\bP})\Psi_I^c-\phi_{\pm,I}^0\|_{L^2}+\cfrac{C}{c} \, .
\end{equation*}
The assumed initial convergence proves convergence in $C^0(I;L^2)$, which proves \eqref{eq:scaled_schrodinger_limit} and \eqref{eq:negative_scaled_schrodinger_limit}.\\
Next, as $\Lambda_\pm\phi_\pm^c=\phi_\pm^c$ and using the projector estimate, we get
\begin{equation*}
\|(\I_N-\Pi_\pm)\phi_\pm^c\|_{L^2}
=\|(\Lambda_\pm-\Pi_\pm)\phi_\pm^c\|_{L^2}
\leq\cfrac{C}{c} \, .
\end{equation*}
Passing to the limit (in $c$) yields $\Pi_\pm\phi_\pm^0=\phi_\pm^0$, which completes the proof.

\section{Elementary decomposition of $\textrm{C}(\Sigma_j)$ and $S_j$}\label{append2}
In this appendix, we detail the decomposition of $\bC(\Sigma_j)$ and $S_j$.

\medskip

\noindent\textbf{Elementary decomposition of $\textrm{C}(\Sigma_j)$.}
For $l=1,\dots,\ell_S-1$, set
\begin{eqnarray*}
D_l := \prod_{k=1}^{l-1} \textrm{CZ}(k,l),
\end{eqnarray*}
where $\textrm{CZ}(a,b)$ is the controlled-$Z$ gate between qubits $a$ and $b$ such that
\begin{eqnarray*}
\textrm{CZ}(a,b)|x\rangle_a|y\rangle_b = (-1)^{xy}|x\rangle_a|y\rangle_b, \,\,\, x,y \in\{0,1\} \, ,
\end{eqnarray*}
where $|x\rangle_a = |0 \rangle=(1,0)^T$ (resp. $|1 \rangle=(0,1)^T$) if $x=0$ (resp. $x=1$) where the label $a$ refers to considered qubit in state $|x\rangle$. This can be rewritten as 
\begin{eqnarray*}
\textrm{CZ}(a,b)=(\I_a\otimes H_b)\,\textrm{CNOT}(a\to b)\,(\I_a\otimes H_b) \, ,
\end{eqnarray*}
where
\begin{eqnarray*}
\textrm{CNOT}(a\to b)\,|x\rangle_a |y\rangle_b=|x\rangle_a\,|y\oplus x\rangle_b,\qquad x,y\in\{0,1\} \, ,
\end{eqnarray*}
with $\oplus$ denoting addition modulo $2$. Then
\begin{align*}
\textrm{C}(\Sigma_{2l-1}) &= D_l \; \textrm{CNOT}(0\to l)\; D_l,\\
\textrm{C}(\Sigma_{2l})   &= D_l \; S_l \; \textrm{CNOT}(0\to l)\; S_l^\dagger \; D_l,
\end{align*}
where $S=\mathrm{diag}(1,i)$ is the phase gate acting on qubit $l$. For the remaining operator $\Sigma_n=\sigma_z^{\otimes \ell_S-1}$,
$\textrm{C}(\Sigma_n)$ is a multi-controlled phase that can be implemented
using a ladder of $\textrm{CNOT}$ gates followed by a controlled-$Z$
rotation.

\medskip

\noindent\textbf{Elementary decomposition of $S_j$.}
For $j=2l-1$,
\begin{eqnarray*}
S_{2l-1} = D_l\; \textrm{CNOT}(0\to l)\; D_l\; H_{N_2}\; D_l\;\textrm{CNOT}(0\to l)\; D_l,
\end{eqnarray*}
and for $j=2l$,
\begin{eqnarray*}
S_{2l}=D_l\;S_l\;\textrm{CNOT}(0\to l)\;S_l^\dagger\;D_l\;H_{N_2}\;D_l\;S_l\;\textrm{CNOT}(0\to l)\;S_l^\dagger\;D_l.
\end{eqnarray*}
\section{Elementary-gate implementation of $Q_f(t,\Delta t)$}\label{append3}
Let $|\bx\rangle$ denote the position register and let $|0^p\rangle$ be a $p$-qubit value register used for reversible evaluation of $f(\bx)$. For $\gamma_1(t)=0$, define the classically computed phase coefficient
\begin{equation*}
\lambda(t,\Delta t)=\cfrac{\Delta t}{\hbar}e^{\gamma_2(t)+\gamma_3(t)}.
\end{equation*}
For general $\gamma_1(t)$, include the additional factor $e^{\gamma_1(t)}$. Midpoint evaluation and the appropriate substep duration are used for the second-order scheme.

Choose a signed fixed-point approximation $f(\bx)\approx\kappa z(\bx)$, where $\kappa>0$ is a fixed scale and the integer $z(\bx)$ is encoded on $p$ qubits in two's-complement form. Writing its bits as $b_r(\bx)$,
\begin{equation*}
z(\bx)=\sum_{r=0}^{p-1}w_r b_r(\bx),
\qquad w_r=2^r\ (r<p-1),\qquad w_{p-1}=-2^{p-1}.
\end{equation*}
The range and precision are chosen to cover the values of $f$ on the computational grid. A reversible arithmetic circuit implements
\begin{equation*}
U_{\mathrm{calc}}:\quad |\bx\rangle|0^p\rangle
\mapsto |\bx\rangle|z(\bx)\rangle,
\end{equation*}
with any additional arithmetic workspace cleaned or subsequently uncomputed. The function-evaluation circuit does not depend on the time step; the temporal coefficient enters only through the rotation angles.

Introduce a phase qubit initialized in $|0\rangle$ and use $R_z(\theta)=\exp(-{\tt i}\theta\sigma_z/2)$. Apply
\begin{equation*}
U_{\mathrm{phase}}(t,\Delta t)
=\prod_{r=0}^{p-1}\mathrm{C}_rR_z(\theta_r),
\qquad \theta_r=2\lambda(t,\Delta t)\kappa w_r,
\end{equation*}
where the value bit $b_r$ controls a rotation on the phase qubit. Since $R_z(\theta)|0\rangle=e^{-{\tt i}\theta/2}|0\rangle$, these rotations produce the phase $e^{-{\tt i}\lambda\kappa z(\bx)}$. The sequence $U_{\mathrm{calc}}^\dagger U_{\mathrm{phase}}U_{\mathrm{calc}}$ therefore acts as
\begin{equation*}
|\bx\rangle|0^p\rangle|0\rangle
\mapsto e^{-{\tt i}\lambda(t,\Delta t)\kappa z(\bx)}
|\bx\rangle|0^p\rangle|0\rangle.
\end{equation*}
Both ancillary registers return to their initial states and can be reused. On the position register, this approximates
\begin{equation*}
|\bx\rangle\mapsto e^{-{\tt i}\lambda(t,\Delta t)f(\bx)}|\bx\rangle.
\end{equation*}
The full operator $Q_f(t,\Delta t)$ acts as the identity on the spinor register, which precedes the position register in our encoding. If the function approximation has uniform error at most $\varepsilon_f$ on the grid, its contribution to the phase error is at most $|\lambda(t,\Delta t)|\varepsilon_f$; errors in the classically computed coefficient and synthesized rotations must also be included in the prescribed phase-error tolerance.

%% file: App-experiment12.tex
\clearpage
\section{Exploratory Dirac dynamics with nonlinear damping}\label{append:kostin_experiment}
This appendix presents an exploratory comparison of Dirac and Schr\"odinger dynamics with a Kostin-type nonlinear damping term. It illustrates mass-dependent localization in this auxiliary model. The state-dependent damping differs from the linear, unitary Bregman-scaled evolution studied in the main text, and its efficient gate-based quantum implementation remains open. These results therefore provide supplementary motivation rather than validation of the proposed RQBA or its convergence properties.

\begin{figure}[htbp]
  \centering
\includegraphics[width=0.9\textwidth,height=0.3\textheight,keepaspectratio]{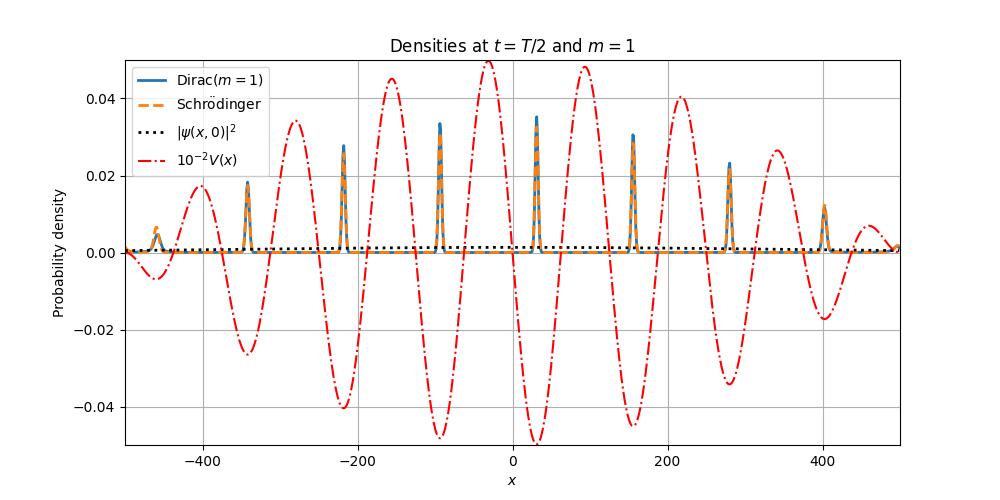}\\
\includegraphics[width=0.9\textwidth,height=0.3\textheight,keepaspectratio]{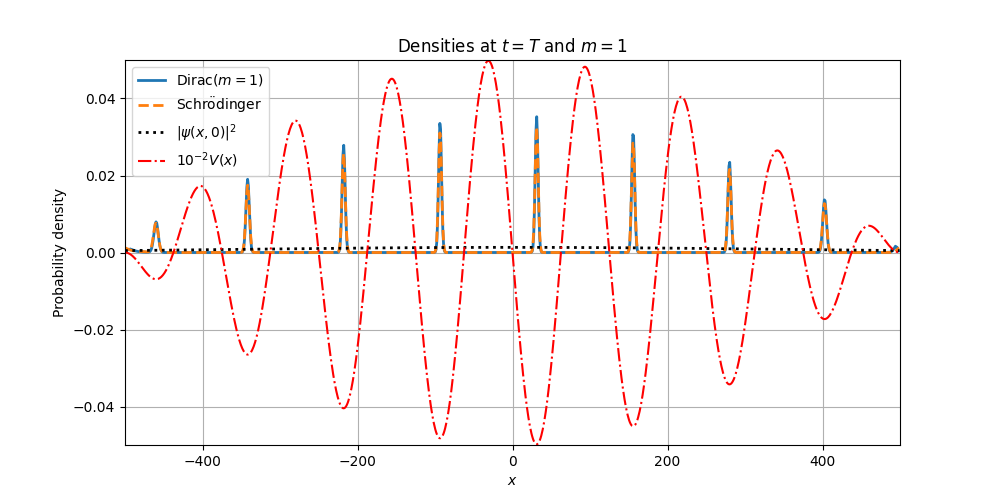}\\
\includegraphics[width=0.9\textwidth,height=0.3\textheight,keepaspectratio]{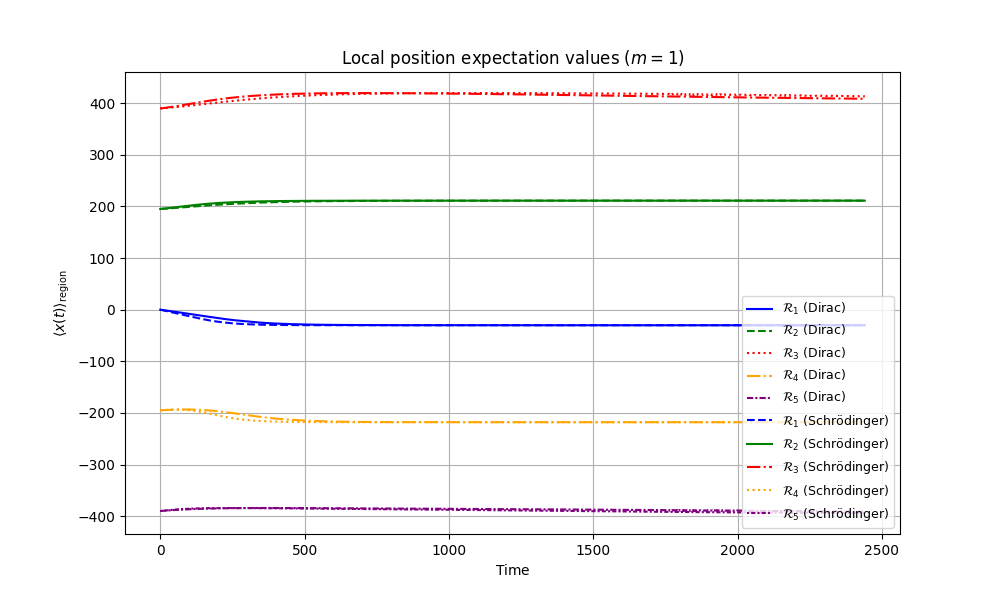}
\caption{{\bf Supplementary experiment.} For $m=1$. (Top) Probability densities $\rho(x,t)$ for Dirac (solid) and Schr\"odinger (dashed) wavefunctions at time $t=T/2$. Initial density shown with dotted lines as well as the potential $f$ ($10^{-2}f(x)$ to fit on the same graph as the particle densities). Probability densities $\rho(x,t)$ for Dirac (solid) and Schr\"odinger (dashed) wavefunctions at final time $t=T$. Initial density shown with dotted lines as well as the potential $f$ ($10^{-2}f(x)$ to fit on the same graph as the particle densities). (Middle) Probability densities $\rho(x,t)$ for Dirac (solid) and Schr\"odinger (dashed) wavefunctions at final time $t=T$. Initial density shown with dotted lines as well as the potential $f$ ($10^{-2}f(x)$ to fit on the same graph as the particle densities).  (Bottom) Regional position expectation values.}
\label{fig1}
\end{figure}

\noindent{\bf Supplementary experiment.}
The considered potential (functional) is defined as follows:
    \begin{eqnarray*}
    f(x) = -5 \Big(1 - \Big(\cfrac{x}{x_\text{max}}\Big)^2\Big) \sin\Big(8\pi\cfrac{x}{x_\text{max}} \Big) \, .
    \end{eqnarray*}
In this example, we select a Kostin function (see \cite{kostin}) to model the damping of the quantum relativistic particle. Other damping functions could also have been selected. The 1-D Dirac equation with a potential $f$ and mass $m$ and where we have selected $\gamma_i\equiv 0$, reads:
\begin{eqnarray*}
{\tt i} \cfrac{\partial \psi}{\partial t} = - {\tt i} \sigma_x \cfrac{\partial \psi}{\partial x} + m \sigma_z \psi + f(x)\psi + \gamma(\psi)\psi \, ,
\end{eqnarray*}
where $\psi = (\psi_1, \psi_2)^T\in L^2(\R;\C^2)$ is the Dirac spinor, and $\gamma(\psi)$ is the damping strength (Kostin damping) defined as $\gamma(\psi) = \arg(\psi_1)-\langle \arg(\psi_1)\rangle$. The Dirac equation is solved using the numerical scheme developed in \cite{cpc2012} and presented in Section \ref{sec:num_meth}. Initially, the large component is the following normalized (by $\mathcal{N}_0$) Gaussian wavepacket covering the full domain
    \begin{eqnarray*}
    \psi_{1}(x,0) = \exp\Big(-\cfrac{(x-x_0)^2}{2\sigma^2}\Big)/\mathcal{N}_0,\qquad x_0=0,\quad \sigma=500 \, .
    \end{eqnarray*}
    The small component is taken null $\psi_{2} = 0$. We also compare the result with a Schr\"odinger equation modeling a damped quantum nonrelativistic particle using similar data. The latter is solved using a Fourier method (see for instance \cite{keitel,cpc2017}) in combination with a second order Strang splitting \cite{strang}.  In order to compute the local mean positions, we define five spatial regions:
    \begin{eqnarray}
      \left.
    \begin{array}{lclc}
      \label{Region1}
\mathcal{R}_1: & -100 \le x \le 100, & \mathcal{R}_2: & 100 < x \le 300, \\
\mathcal{R}_3: & 300 < x \le 500, & \mathcal{R}_4: & -300 \le x < -100, \\
\mathcal{R}_5: & -500 \le x < -300 \, .
    \end{array}
    \right.
    \end{eqnarray}
In Regions $\mathcal{R}_{\ell}$ ($\ell=1,\cdots,5$), the mean positions are given by 
\begin{eqnarray}\label{Region2}
\langle x \rangle_{\mathcal{R}_{\ell}} = \cfrac{\int_{\mathcal{R}_{\ell}} x |\rho(x,t)|^2 dx}{\int_\mathcal{R} |\rho(x,t)|^2 dx}\, ,
\end{eqnarray}
where $\rho=|\psi_1|^2+|\psi_2|^2$. The numerical data is as follows: the computational domain is $[-500,500]$, the number of gridpoints is $N_x = 1024$ and the time-step is chosen as $\Delta t = \Delta x/c$ (CFL=1). The number of time iterations is $2500$ and the final time is $T=2500\Delta t$.
In the experiments we also take $\gamma=1$ (damping) and $c=1$. We consider three cases: $m=1$, $m=3/2$ and $m=2$, in order to illustrate the relativistic effect when the mass of the particle increases. In Fig. \ref{fig1} (Top) (resp. (Middle)) we report the relative density at time $T/2$ (resp. at final time $T$), for the Schr\"odinger equation and Dirac equation for a particle of mass $m=1$, showing in both cases the concentration of the particle probability density in the vicinity of the local minima. 

In Fig. \ref{fig1} (Bottom), we report the local expectation values (in the 5 subdomains) for the Dirac equation,  as function of time, illustrating the rapid convergence towards the local minima.  

In Figs. \ref{fig2} and \ref{fig3}, we consider the exact same test, but this time with a mass of $m=3/2$ and $m=2$ (heavier particle). Unlike the previous case, the relativistic effects come into play and the quantum particle escapes local minima and tends to be localized at the potential maxima (from the antiparticle component), while the nonrelavistic particles remain localized in the local minima.

\begin{figure}[htbp]
  \centering
  \includegraphics[width=1.0\textwidth]{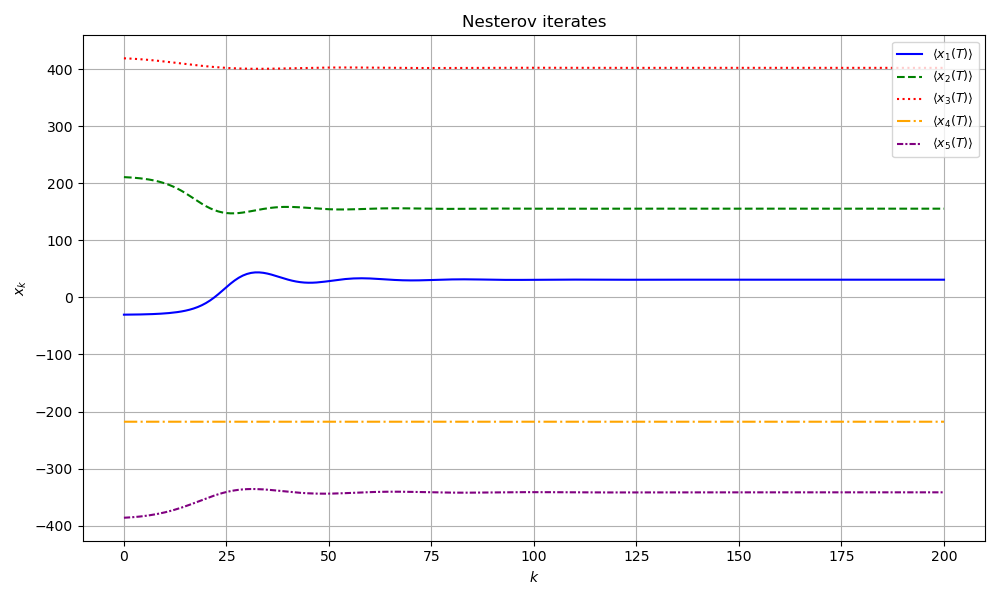}\\
    \includegraphics[width=1.0\textwidth]{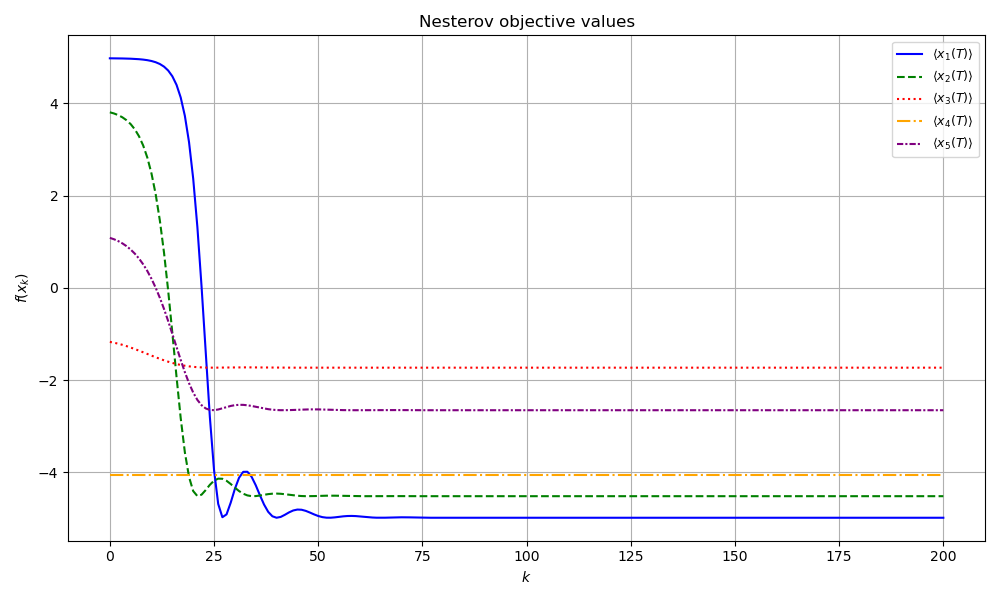}
\caption{{\bf Supplementary experiment.}  Nesterov convergence where $x_0=\langle x(T)\rangle_{\ell}$ with $\ell=1,\cdots,5$. (Top) Graph $\{(k,x_k) \,\, : \,\, k\geq 0\}$. (Bottom) $\{(k,f(x_k)) \,\, : \,\, k\geq 0\}$.}
\label{fig4bis}
\end{figure}

\begin{figure}[htbp]
  \centering
  \includegraphics[width=0.9\textwidth,height=0.3\textheight,keepaspectratio]{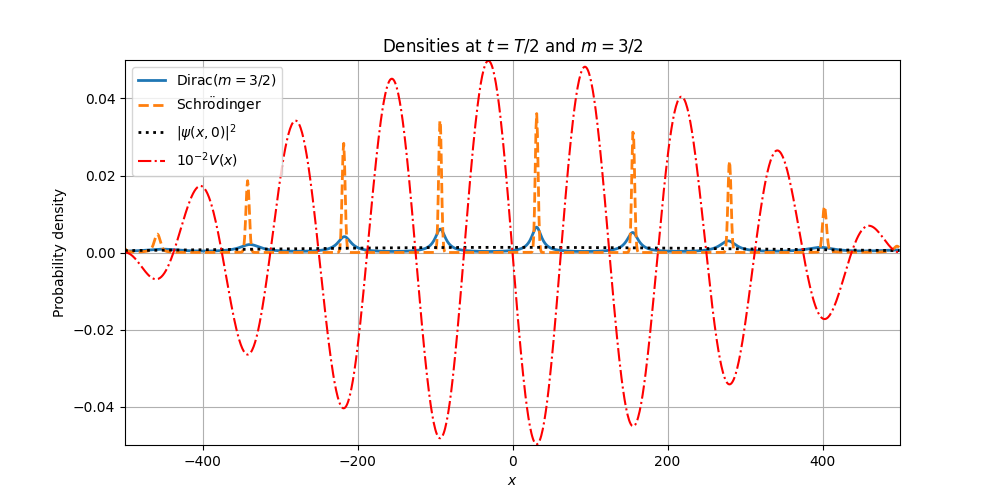}\\
\includegraphics[width=0.9\textwidth,height=0.3\textheight,keepaspectratio]{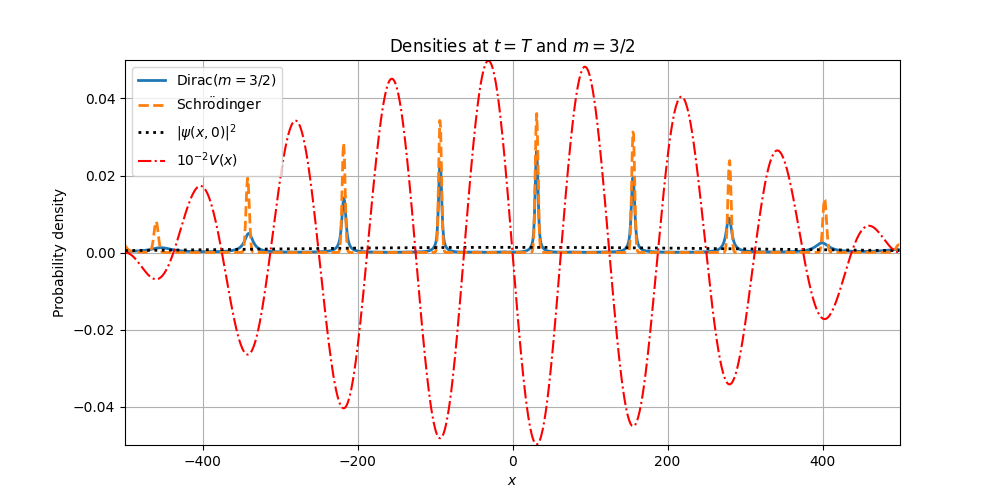}\\
\includegraphics[width=0.9\textwidth,height=0.3\textheight,keepaspectratio]{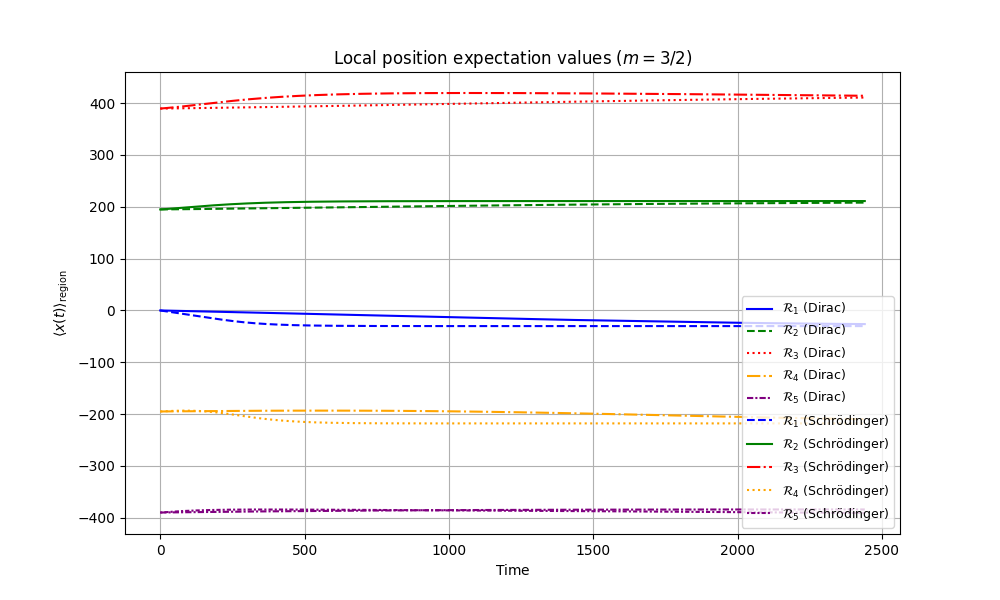}
\caption{{\bf Supplementary experiment.} For $m=3/2$.  (Top) Probability densities $\rho(x,t)$ for Dirac (solid) and Schr\"odinger (dashed) wavefunctions at time $t=T/2$. Initial density shown with dotted lines as well as the potential $f$ ($10^{-2}f(x)$ to fit on the same graph as the particle densities). (Middle) Probability densities $\rho(x,t)$ for Dirac (solid) and Schr\"odinger (dashed) wavefunctions at final time $t=T$. Initial density shown with dotted lines as well as the potential $f$ ($10^{-2}f(x)$). (Bottom) Regional position expectation values.}
\label{fig2}
\end{figure}

\begin{figure}[htbp]
  \centering
\includegraphics[width=0.9\textwidth,height=0.3\textheight,keepaspectratio]{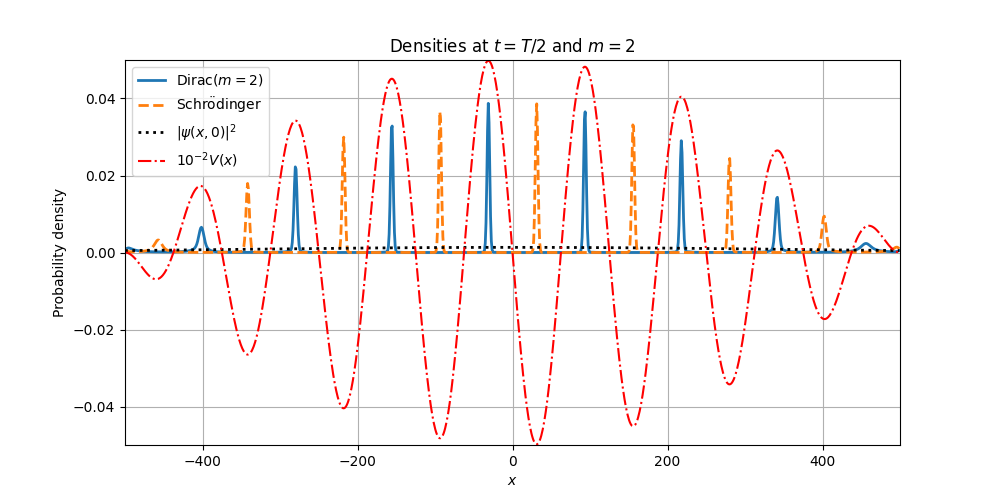}\\
\includegraphics[width=0.9\textwidth,height=0.3\textheight,keepaspectratio]{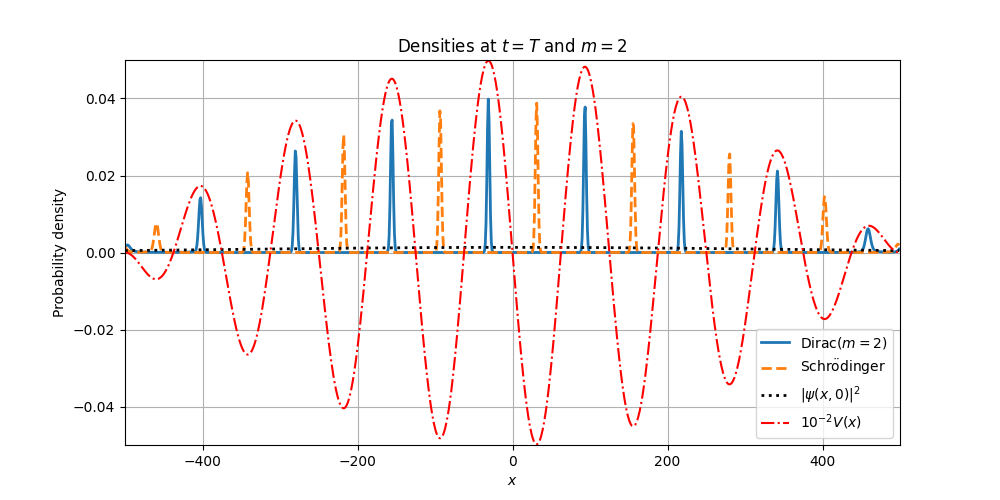}\\
\includegraphics[width=0.9\textwidth,height=0.3\textheight,keepaspectratio]{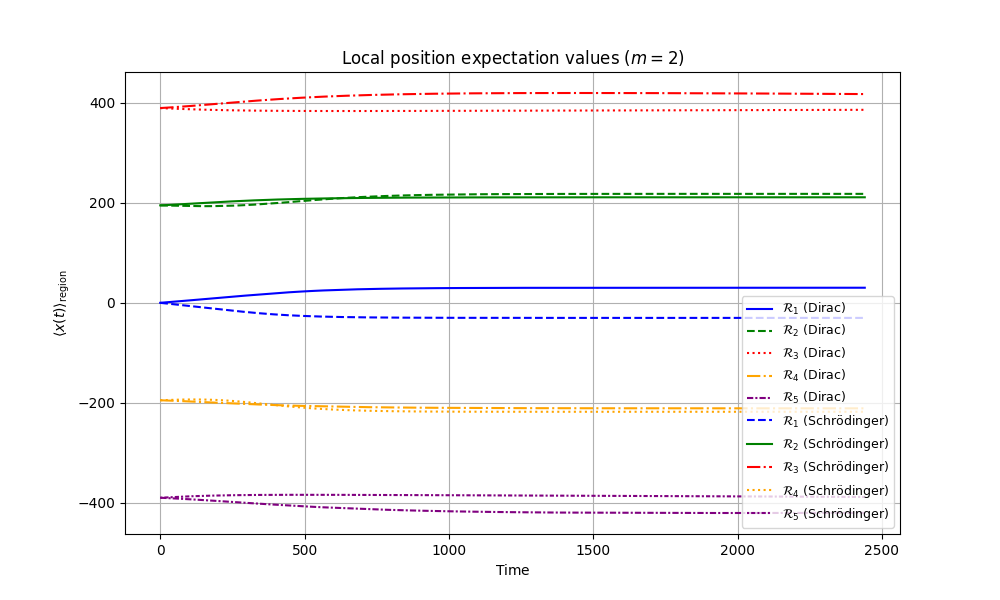}
\caption{{\bf Supplementary experiment.} For $m=2$. (Top) Probability densities $\rho(x,t)$ for Dirac (solid) and Schr\"odinger (dashed) wavefunctions at time $t=T/2$. Initial density shown with dotted lines as well as the potential $f$ ($10^{-2}f(x)$ to fit on the same graph as the particle densities). (Middle) Probability densities $\rho(x,t)$ for Dirac (solid) and Schr\"odinger (dashed) wavefunctions at final time $t=T$. Initial density shown with dotted lines as well as the potential $f$ ($10^{-2}f(x)$).  (Bottom) Regional position expectation values.}
\label{fig3}
\end{figure}

For the sake of completeness, we show the convergence graph of a classical Nesterov algorithm (with learning rate equal to $5$) starting from $\langle x(T)\rangle_{\ell}$ with $\ell=1,\cdots,5$ and where $m=1$ and $T=25000\Delta t$ in the Dirac solver. More specifically, in Fig. \ref{fig4bis} (Top), we report $\{(k,x_k) \,\, : \,\, k\geq 0\}$ with $x_0=\langle x(T)\rangle_{\ell}$ with $\ell=1,\cdots,5$ and in Fig. \ref{fig4bis} (Bottom), we report $\{(k,f(x_k)) \,\, : \,\, k\geq 0\}$ showing the effect of the preliminary Dirac computation.

\begin{figure}[htbp]
  \centering
\includegraphics[width=1.0\textwidth]{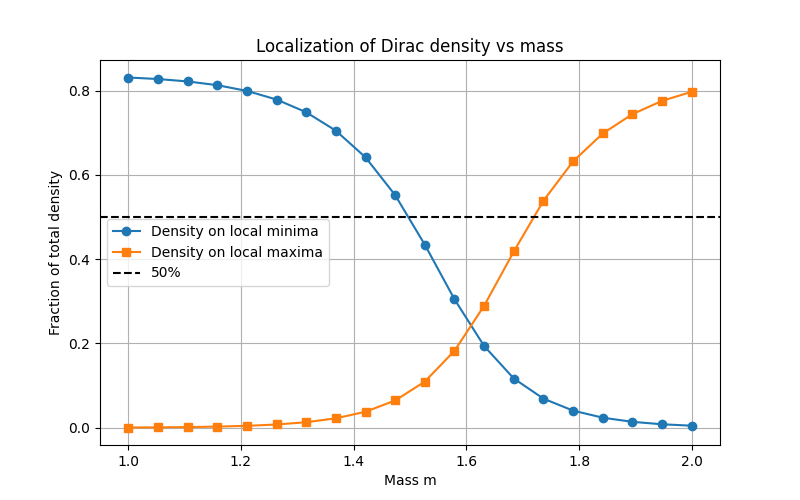}
\caption{{\bf Supplementary experiment.} Fraction density in local minima and maxima: Graph of $f_\mathrm{min}$ and $f_\mathrm{max}$ at final time.}
\label{fig4}
\end{figure}

We observe that, by varying its mass and exploiting the antiparticle component of the Dirac spinor (negative energy states), a relativistic quantum particle can escape from local minima. We also notice that the convergence is slowed down in comparison to Schr\"odinger when the mass increases  above $m > 1$. Roughly speaking, for $m \leq 3/2$ the relativistic particle is localized around the local minima, while for $m>1.6$ the relativistic particle is localized around the local maxima. Thus, the main goal of the following experiment is to investigate how the mass parameter $m$ affects the fraction of the wavefunction localized around the local minima and maxima of the potential $f(x)$. \\
We first define the regions of interest around local minima and maxima:
\begin{align}
\mathcal{R}_\mathrm{min} &= \Big\{ x : f(x) < \cfrac{1}{2}\min f(x) \Big\}, \\
\mathcal{R}_\mathrm{max} &= \Big\{ x : f(x) > \cfrac{1}{2}\max f(x) \Big\} \, .
\end{align}
For each region, the {\it fraction of density} is computed as follows
\begin{equation*}
f_\mathrm{min} = \int_{\mathcal{R}_\mathrm{min}} \rho(x) dx, \quad
f_\mathrm{max} = \int_{\mathcal{R}_\mathrm{max}} \rho(x) dx,
\end{equation*}
where $\rho$ is the total probability density. Hence by definition, $f_\mathrm{min} + f_\mathrm{max} \le 1$. To study the effect of the mass, we evaluate for different values of $m \in [m_\mathrm{min}, m_\mathrm{max}]$, the corresponding density at final time $T$, and evaluate $f_\mathrm{min}(m)$ and $f_\mathrm{max}(m)$. We then report the graph of  $f_\mathrm{min}(m)$ and $f_\mathrm{max}(m)$ as a function of $m$. Using the same numerical data as above (with $T=2500\Delta t$), we report in Fig. \ref{fig4}, the graph $m \in [1,2] \mapsto f_\mathrm{min}(m)$ and $m \in [1,2] \mapsto f_\mathrm{max}(m)$, for $20$ different values of $m$.  We numerically observe a ``critical mass'' $m_c\approx 1.6$, where the Dirac spinor is ``equally distributed'' between potential minima and maxima. 

\clearpage